\let\PRDkernelLabel\label
\documentclass[aps,prd,onecolumn,11pt,notitlepage,tightenlines,superscriptaddress,amsmath,amssymb,nofootinbib]{revtex4-2}

\makeatletter
\ifdefined\IfFormatAtLeastTF
  \IfFormatAtLeastTF{2023-06-01}{%
    \let\label\PRDkernelLabel
    \let\ltx@label\label
  }{}
\fi
\makeatother
\usepackage{bm}
\usepackage{mathrsfs}
\usepackage{microtype}
\usepackage[unicode,hidelinks]{hyperref}
\allowdisplaybreaks[2]
\newcommand{\dd}{\mathrm{d}}
\newcommand{\ii}{\mathrm{i}}
\newcommand{\kb}{\boldsymbol{k}}
\newcommand{\vb}{\boldsymbol{v}}
\newcommand{\Ab}{\boldsymbol{A}}
\newcommand{\Sb}{\boldsymbol{S}}
\newcommand{\Fb}{\boldsymbol{F}}
\newcommand{\gb}{\boldsymbol{g}}
\newcommand{\Pb}{\mathcal{P}}
\newcommand{\Qb}{\mathcal{Q}}
\newcommand{\av}[1]{\left\langle#1\right\rangle}

\hypersetup{
  pdftitle={Spin-induced wakes and longitudinal drag in stratified self-interacting dark matter},
  pdfauthor={Yu Wang, Meilin Liu, Haiguang Xu}
}

\makeatletter
\let\@bibdataout@init\relax
\let\auto@bib@innerbib\@empty
\let\write@bibliographystyle\relax
\makeatother

\begin{document}

\title{Spin-induced wakes and longitudinal drag\texorpdfstring{\\}{ }in stratified self-interacting dark matter}
\author{Yu Wang}
\affiliation{School of Physics and Astronomy, Shanghai Jiao Tong University, Shanghai 200240, China}
\affiliation{School of Aeronautics and Astronautics, Shanghai Jiao Tong University, Shanghai 200240, China}

\author{Meilin Liu}
\email{meilin.liu@sjtu.edu.cn}
\affiliation{School of Aeronautics and Astronautics, Shanghai Jiao Tong University, Shanghai 200240, China}

\author{Haiguang Xu}
\affiliation{School of Physics and Astronomy, Shanghai Jiao Tong University, Shanghai 200240, China}

\author{Shoupan Liu}
\affiliation{School of Aeronautics and Astronautics, Shanghai Jiao Tong University, Shanghai 200240, China}

\date{\today}

\begin{abstract}
We investigate spin-dependent dynamical friction in stratified self-interacting dark matter. The gravitomagnetic field of a spinning compact object induces a transverse mass current, which generates a gravitational wake in the presence of a background density gradient. Using a conserving kinetic model, we derive the retarded response at finite collision rates. For steady motion perpendicular to the density gradient, we find that the density wake and the reaction of the mass-induced current contribute equally to the longitudinal force. After including the boost-induced scalar contributions, the combined far-zone correction in the collisionless limit approaches one third of the density-wake contribution alone at low speeds and changes sign at a unique critical speed. We further derive the leading shift of this critical speed due to weak collisions.
\end{abstract}
\maketitle

\section{Introduction}
\label{sec:intro}
A compact object moving through dark matter pulls matter into its wake. Spin also drives a transverse current. In a stratified medium that current transports matter across surfaces of different density, so even a divergence-free velocity perturbation can change the local density. The central question is whether the resulting gravitational pull survives when one includes the reciprocal force of the mass-induced current on the spinning source. The answer matters for extreme-mass-ratio inspirals (EMRIs), in which small changes of orbital power can accumulate over many gravitational-wave (GW) cycles. Relativistic waveform and postadiabatic self-force calculations supply the vacuum reference for this comparison \cite{Chua2021,ChapmanBird2025,Mathews2026,Lewis2026,Upton2026}.

Relativistic treatments of collisionless environments and dark-matter-induced corrections to postadiabatic waveforms have clarified the importance of the phase-space distribution, rather than the density alone \cite{Vicente2025,Rahman2026}. Calculations for different halo models and rotating dark matter spikes, including studies of density and velocity distributions around central black holes, illustrate the sensitivity of the inspiral to the background configuration \cite{Gliorio2025,Mitra2025,Chen2026NFW,Chen2026Kerr}. Related work on intermediate mass-ratio inspirals emphasizes the role of the initial distribution and the halo geometry \cite{Wade2026,Shadykul2025}, while rotating-halo and Galactic-center EMRI models explore other orbital and environmental regimes \cite{Meng2025,Feng2026}. Relativistic accretion-disk torques constitute a different environmental mechanism \cite{Hegade2025A,Hegade2025B}. Waveform tests and parameter-inference studies further motivate distinguishing such effects from changes in the underlying compact-object parameters \cite{Wilcox2024,Zi2026,Copparoni2026}. The response of a classical particle medium considered here is not the same as tidal or structural effects of neutron-star secondaries, nor the dynamics of a coherent bosonic configuration \cite{KarydasBertone2026,Macedo2026}.

The standard starting point for gravitational drag is the response to a moving mass. In Chandrasekhar's treatment of a collisionless medium, the force follows from gravitational encounters with the background particles; in Ostriker's gaseous calculation it follows from the retarded density wake and the propagation of pressure disturbances \cite{Chandrasekhar1943,Ostriker1999}. Density gradients already enter the encounter theory of local dynamical friction \cite{Just2005}. In a fluid the mass potential $U$ gives the acoustic source $\nabla\cdot(\rho_0\nabla U)$, including a term $\nabla\rho_0\cdot\nabla U$ \cite{Eytan2024}. The global response on a curved trajectory also depends on the radial structure of the medium \cite{Gagnier2026}. For a transverse spin potential, the homogeneous divergence vanishes and the gradient term is the leading scalar source.

Self-interacting dark matter (SIDM) introduces a further time and length scale: particles exchange momentum and energy through collisions while the gravitational perturbation is propagating. The motivation for SIDM and its astrophysical tests have been reviewed in Refs.~\cite{TulinYu2018,Adhikari2025}. Fischer and Sagunski studied the dependence of dynamical friction on the interaction strength \cite{FischerSagunski2024}. Wang, Liu, and Xu investigated how SIDM corrections to the drag enter an EMRI waveform \cite{WangLiuXu}. Here the target is the term odd under reversal of the secondary spin, with the background held fixed. The role of self-interactions in the evolution of black-hole binaries provides further motivation for a transport description \cite{Alonso2024}. In particular, the transport efficiency depends on the angular structure of the scattering law; a collision count is not sufficient to determine the relaxation of a velocity-space perturbation \cite{Arido2025}.

The halo itself also evolves because of the same interactions. Resonant self-interaction models can change the gravothermal evolution of halos and their approach to core collapse \cite{KamadaKim2024,Tran2024,Tran2025}; numerical convergence and the implementation of SIDM transport are important in determining the resulting structure \cite{Mace2024,Zier2026}. Recent studies have addressed self-gravitating halo evolution, relativistic collapse, merger histories, and the calibration of collapse time scales \cite{Kamionkowski2026,Gu2026,Silverman2026,Bosch2026}. The interplay of heat transport, dissipative processes and compact objects is another relevant direction \cite{Schmidt2026}. These works motivate keeping the equilibrium profile and the response model distinct: a local calculation of a wake is not a solution of the global halo-evolution problem. We therefore prescribe supported local equilibria and state explicitly the scale conditions under which their response can be used.

A second ingredient arises from the spin of the compact secondary. The spin changes vacuum orbital motion through the spin--curvature coupling; spinning-particle solutions, relativistic inspirals and spin-dependent GW fluxes provide the appropriate vacuum baseline \cite{WitzanyPiovano2024,Drummond2024,Piovano2025,Piovano2026,Skoupy2025}. In a medium the spin has an additional role, because it generates a velocity-dependent gravitomagnetic perturbation of the surrounding matter. Gravitomagnetic scattering in stellar systems and the spin--curvature force in a prescribed halo have different origins \cite{Cashen2017,Costa2018}. Relativistic scattering by rotating black holes has been shown to produce spin-sensitive transverse forces \cite{Dyson2024}, and simulations in scalar dark matter exhibit a gravitational Magnus effect \cite{Wang2024}. For gaseous EMRIs, the inclusion of drag and spin-dependent environmental forces can alter waveform inference of the secondary's spin \cite{Lui2026}. The mass and spin of a secondary may themselves evolve through accretion of collisionless dark matter \cite{Karydas2026}. These effects must be distinguished from the response of elastic classical SIDM and from the spin of the central massive black hole, which can alter the halo and orbital background even if the secondary is nonspinning.

Relativistic wind simulations have varied black-hole spin and an imposed transverse density gradient together \cite{Lora2015,Cruz2026}. They resolve shock morphology and accretion fluxes, including a joint dependence on spin and stratification. Here we isolate the term linear in each of $\boldsymbol S$ and $\gb=\nabla\ln\rho_0$ in the gravitational reaction of a weakly perturbed medium. The relevant distinction is between momentum captured at the inner boundary and the force exerted by the perturbed matter outside the strong-deflection region. In particular, the finite-rate response derived below can be varied at fixed density and velocity dispersion.

Elastic collisions must be treated in a way that preserves the total mass, momentum, and kinetic energy of the dark matter. In particular, replacing the frequency in a collisionless susceptibility by a complex frequency with an arbitrary imaginary part does not in general preserve these constraints. We construct a five-invariant relaxation model in which the collision term acts only on nonconserved velocity moments. The choice is deliberately minimal: it describes the effect of a finite relaxation rate while avoiding an identification with any particular microscopic differential cross section. The medium is treated in a locally supported, Jeans-stable patch; the spin perturbation is weak and its Fourier wavelengths are short compared with the stratification scale but long compared with the strong-deflection region.

The remainder of this paper is organized as follows.
In Sec.~\ref{sec:picture}, we introduce the relevant physical
scales and discuss the symmetry constraints on spin-dependent
forces in homogeneous and stratified media.
Section~\ref{sec:kinetics} establishes the conserving linearized
kinetic framework for self-interacting dark matter.
In Secs.~\ref{sec:transverse} and~\ref{sec:selection}, we derive
the transverse gravitomagnetic response and establish a
selection rule for the mass--spin interaction in a homogeneous
medium.
Section~\ref{sec:gradient} identifies the physical origin of
the gradient-induced density response and discusses the
conditions for matching to the Kerr near region.
In Secs.~\ref{sec:finitegrad} and~\ref{sec:finiteforce}, we
derive the spin-induced density wake and its gravitational
force at finite collision rates, including the collisionless
limit and the leading weak-collision correction.
Section~\ref{sec:combined} combines the density wake, the
reaction of the mass-induced current, and the boost-induced
scalar contributions to determine the longitudinal force
and its dependence on the source velocity.
In Sec.~\ref{sec:acoustic}, we investigate the acoustic
response of an isentropic medium.
Section~\ref{sec:phase} examines the contribution of the
density wake to the accumulated gravitational-wave phase
of an EMRI.
Finally, we summarize our results and discuss their
implications and limitations in Sec.~\ref{sec:discussion}.
Additional derivations and consistency checks are presented
in the Appendices.

Throughout this paper, we adopt geometrized units $G=c=1$
unless otherwise stated.
The central black hole has mass $M$, while the secondary
has mass $m_\star$ and spin $\boldsymbol S$.
The local dark-matter density, one-dimensional velocity
dispersion, and relaxation rate are denoted by $\rho_\chi$,
$\sigma$, and $\nu$, respectively.
The velocity $\boldsymbol V$ is measured relative to the
surrounding medium.

\section{Local scales and force geometry}
\label{sec:picture}
\subsection{Scale hierarchy}

The competing lengths are the gravitational focusing scale, the mean free path, and the density-gradient scale,
\begin{align}
 b_{\rm foc}&\sim\frac{Gm_\star}{V^2+\sigma^2}, &
 \lambda_{\rm mfp}&\sim\frac{1}{\rho_\chi(\sigma_{\rm tr}/m_\chi)},\nonumber\\
 L_\rho&=|\boldsymbol g|^{-1}.&&
 \label{eq:scalesphysics}
\end{align}
On a Fourier scale $k^{-1}$ we require both $kL_\rho\gg1$ and $kb_{\rm foc}\ll1$ for a local, weak-deflection far-zone calculation.  Collisionless propagation corresponds to $k\lambda_{\rm mfp}\gg1$, whereas hydrodynamic propagation requires $k\lambda_{\rm mfp}\ll1$ together with a driving frequency slow compared with the collision rate. The same halo may exhibit both regimes on different length scales. The transport cross section and the local equilibrium cannot generally be specified independently in a global halo model. A Jeans-stable or explicitly infrared-regulated domain is additionally needed for the density response.  A spin-sensitive force coefficient obtained from one such window is not a full physical answer until the omitted regions and overlap subtraction are specified.

\subsection{Symmetry constraints}

\label{sec:symmetry}
For a parity-even, homogeneous, isotropic and unpolarized medium, the available vectors are $\Sb$ (axial) and $\boldsymbol{V}$ (polar). A force (polar) linear in $\Sb$ must have the structure
\begin{equation}
\Fb_{S}^{(1)}=\mathcal{A}(V,\rho_\chi,\sigma,\nu,\ldots)\,\Sb\times\boldsymbol{V}.
\label{eq:symmetry}
\end{equation}
No microscopic assumption fixes $\mathcal{A}$ or even guarantees it to be nonzero. Nevertheless,
\begin{equation}
\Fb_{S}^{(1)}\cdot\boldsymbol{V}=0
\label{eq:nowork}
\end{equation}
within this symmetry class.  The coefficient $\mathcal A$ is a dynamical response, not a thermodynamic positivity coefficient; its sign cannot be inferred by analogy with an ordinary spinning ball.  Equation \eqref{eq:nowork} is a statement about the instantaneous power of a force and not a claim that the orbit is unaffected; a transverse force may modify orbital geometry.

At first order in a single spatial gradient $\gb=\nabla\ln\rho_\chi$, and linear order in the spin, additional polar structures are allowed. A convenient basis at nonzero $V$ is
\begin{align}
\Fb_{S,\nabla}^{(1)}={}&A_1\,\Sb\times\gb
+A_2[\Sb\cdot(\boldsymbol{V}\times\gb)]\boldsymbol{V}\nonumber\\
&+A_3(\boldsymbol V\cdot\gb)(\Sb\times\boldsymbol V)
 +O(S|\gb|^2).
\label{eq:gradientbasis}
\end{align}
The coefficients are scalar functions of the local parameters and have the dimensions required by each term. Equivalent vector bases follow from the three-dimensional vector identities; in particular $[\Sb\cdot(\boldsymbol V\times\gb)]\gb$ is second order in the gradient and is not included here. Their values depend on the collision physics and the background profile. If $\Sb=S\hat{\boldsymbol z}$, $\boldsymbol{V}=V\hat{\boldsymbol\phi}$ and $\gb=g_r\hat{\boldsymbol r}$, $\Sb\times\gb=Sg_r\hat{\boldsymbol\phi}$ is a \emph{possible} tangential contribution. Symmetry permits it but does not determine its amplitude or sign.

\section{Conserving linearized SIDM kinetics}
\label{sec:kinetics}
\subsection{Background and collision invariants}
We evaluate the Gaussian moments analytically and use SymPy 1.14.0 to check the weak-collision series coefficients.
We use a mass phase-space density $f(t,\boldsymbol{x},\vb)$ and a local Maxwellian
\begin{equation}
 f_0(\vb)=\rho_\chi\,F_0(\vb),\qquad
 F_0=(2\pi\sigma^2)^{-3/2}e^{-v^2/(2\sigma^2)},
\label{eq:maxwell}
\end{equation}
with $\int F_0\dd^3v=1$. The unperturbed homogeneous patch is treated as a locally supported equilibrium. Global Jeans stability and the halo's equilibrium background are independent issues; where gravitational self-response is included, we restrict to stable wavelengths or an explicitly specified infrared prescription.

The exact elastic collision operator obeys
\begin{equation}
 \int\dd^3v\,(1,v_i,v^2)\,C_{\chi\chi}[f]=0.
\label{eq:invariants}
\end{equation}
To obtain explicit analytic expressions, we use a five-invariant linearized relaxation model inspired by the BGK construction \cite{BGK1954}. The importance of enforcing conservation in a relaxation-time susceptibility is also illustrated by Mermin's number-conserving response \cite{Mermin1970}; our projection preserves all five elastic invariants rather than density alone. We do not identify the relaxation operator with a general microscopic differential cross section. Write $\delta f=f_0g$, and define the five orthonormal polynomials
\begin{align}
 \psi_0&=1, & \psi_i&=v_i/\sigma\quad(i=1,2,3),\nonumber\\
 \psi_4&=\frac{v^2/\sigma^2-3}{\sqrt6}, &
 \int\dd^3v\,F_0\psi_A\psi_B&=\delta_{AB}.
\label{eq:basis}
\end{align}
The projector and its complement are
\begin{equation}
 \Pb g=\sum_{A=0}^4\psi_A\av{\psi_Ag}_0,
 \qquad\Qb=1-\Pb,
\label{eq:projection}
\end{equation}
where $\av{h}_0=\int F_0h\dd^3v$. A conserving linearized BGK-like collision operator is
\begin{equation}
 C_{\rm lin}[\delta f]=-\nu f_0\Qb g,\qquad \nu>0.
\label{eq:bgk}
\end{equation}
It satisfies Eq. \eqref{eq:invariants} exactly. Moreover,
\begin{equation}
 \int\dd^3v\,F_0g^*\Qb g
 =\av{|\Qb g|^2}_0\geq0,
\label{eq:entropy}
\end{equation}
so the collision term is dissipative in the weighted linearized norm. The constant $\nu$ is a relaxation-model parameter: one cannot universally set $\nu=n_\chi\sigma_Tv$ without evaluating the angular and velocity structure of the microscopic collision kernel.

\subsection{Exact finite-matrix retarded response}
For a perturbation $h_1(\kb,\omega,\vb)$ of the single-particle Hamiltonian, Fourier convention $e^{\ii(\kb\cdot\boldsymbol{x}-\omega t)}$, the linear kinetic equation is
\begin{equation}
 [\nu-\ii(\omega-\kb\cdot\vb)]g
 =s(\vb)+\nu\Pb g,
\label{eq:linearkin}
\end{equation}
where $s=Q/f_0$ is the perturbing Liouville source. Retarded solutions are taken for $\operatorname{Im}\omega>0$ and continued to the real axis from above. Set
\begin{equation}
 D(\vb)=\nu-\ii(\omega-\kb\cdot\vb),
\qquad a_A=\av{\psi_Ag}_0.
\end{equation}
Then
\begin{equation}
 g=D^{-1}\left(s+\nu\sum_A\psi_Aa_A\right),
\end{equation}
which implies a five-dimensional algebraic system:
\begin{align}
 (\delta_{AB}-\nu\mathsf M_{AB})a_B&=b_A,
\label{eq:matrix}\\
 \mathsf M_{AB}&=\av{\psi_A\psi_B/D}_0,\nonumber\\
 b_A&=\av{\psi_As/D}_0.
\end{align}
Thus, whenever the retarded matrix inverse exists,
\begin{equation}
 \bm a=(\mathsf I-\nu\mathsf M)^{-1}\bm b.
\label{eq:finite}
\end{equation}
This is exact \emph{within} the conserving BGK approximation. The bare response is causal and stable. To see this, define $\mathscr L=\nu\Qb-\ii(\omega-\kb\cdot\vb)$ in the Maxwell-weighted velocity space. For a test function $h$ in its domain,
\begin{equation}
 \operatorname{Re}\av{h^*\mathscr Lh}_0
 =\operatorname{Im}\omega\,\av{|h|^2}_0
 +\nu\av{|\Qb h|^2}_0 .
 \label{eq:causalcoercivity}
\end{equation}
For $\operatorname{Im}\omega>0$ there is no homogeneous null solution. The finite-matrix representation then ensures invertibility and analyticity there, since $D^{-1}$ is bounded and analytic and the moment correction is finite rank. For real $\omega$, $\nu>0$ and $k>0$, a null solution would have $\Qb h=0$ and hence $(\kb\cdot\vb-\omega)h=0$; no nonzero Maxwell-square-integrable function has support only on that velocity plane. This establishes invertibility on the real driving axis at finite $k$ and $\nu$ for the bare model. The statement does not exclude Jeans instabilities upon restoring self-gravity, or singular long-wavelength limits. For $\kb=k\hat{\boldsymbol z}$, longitudinal moments $(0,z,4)$ form a $3\times3$ block and transverse moments $(x,y)$ form one-dimensional blocks. All velocity integrals reduce to the plasma dispersion function and its moments (Appendix \ref{app:plasma}).

\subsection{An explicit collisionless density susceptibility}
For a scalar potential $U(\kb,\omega)$ per unit mass, $h_M=U$, the source is
\begin{equation}
 s_M=-\frac{\ii\kb\cdot\vb}{\sigma^2}U.
\end{equation}
At $\nu=0$ the density susceptibility is exactly
\begin{equation}
 \delta\rho_M=\chi_0^R(k,\omega)U,
\qquad
 \chi_0^R=-\frac{\rho_\chi}{\sigma^2}
 [1+\zeta Z(\zeta)],
\label{eq:chi0}
\end{equation}
where $\zeta=(\omega+\ii0^+)/(\sqrt2k\sigma)$ and $Z$ is defined in Appendix \ref{app:plasma}. The static limit $\chi_0^R(k,0)=-\rho_\chi/\sigma^2$ verifies the equilibrium density response. Self-gravity modifies the result through a Poisson denominator:
\begin{equation}
 \chi_{\rm grav}^R
 =\frac{\chi_0^R}{1+(4\pi G/k^2)\chi_0^R},
\label{eq:jeans}
\end{equation}
subject to the Jeans-stability/infrared prescription. In the collisional problem the same construction uses the number moment $a_0$ from Eq. \eqref{eq:finite}; we do not replace it by a collisionless susceptibility.
In fact, the static density susceptibility is an exact check of the conserving closure. At $\omega=0$, the function
\begin{equation}
 g_{\rm stat}=-U/\sigma^2
\label{eq:statg}
\end{equation}
solves Eq. \eqref{eq:linearkin} for any $\nu$, because $\Pb g_{\rm stat}=g_{\rm stat}$ and
\begin{equation}
 [\nu+\ii\kb\cdot\vb]g_{\rm stat}
 =-\frac{\ii\kb\cdot\vb}{\sigma^2}U
 -\frac{\nu U}{\sigma^2}.
\end{equation}
Thus
\begin{equation}
 \chi_\nu^R(k,0)=-\frac{\rho_\chi}{\sigma^2}
\label{eq:chi_static}
\end{equation}
for every collision rate in this local fixed-temperature equilibrium problem. This nontrivial static sum rule would generally fail if $\nu$ were inserted only by the naive substitution $\omega\mapsto\omega+\ii\nu$ in Eq. \eqref{eq:chi0}.

\section{Analytic transverse spin response}
\label{sec:transverse}
\subsection{A controlled far-zone Hamiltonian}
The leading stationary gravitomagnetic field of a spinning source is transverse in Fourier space. In a locally fixed gauge and a weak-field canonical description, parameterize its interaction as
\begin{equation}
 h_S=\lambda_S\vb\cdot\Ab_S,
\qquad
 \Ab_S(\kb)=\ii\mathfrak c_SG
 \frac{\Sb\times\kb}{k^2}e^{-\ii\kb\cdot\boldsymbol X},
\label{eq:spinham}
\end{equation}
where $\kb\cdot\Ab_S=0$. The constants $\lambda_S$ and $\mathfrak c_S$ are fixed by the convention used in matching to the far-zone linearized Kerr metric, rather than adjusted to reproduce a desired force. The \emph{physical} transport velocity in this canonical model is $\partial_{\vb}h=\vb+\lambda_S\Ab_S$. Its distinction from the canonical velocity moment is necessary when discussing gauge-related contact terms.

For a homogeneous Maxwellian the spin source is
\begin{equation}
 s_S=-\ii\lambda_S\frac{(\kb\cdot\vb)(\Ab_S\cdot\vb)}{\sigma^2}.
\label{eq:spinsource}
\end{equation}
Choose $\kb=k\hat{\boldsymbol z}$ and $\Ab_S=A\hat{\boldsymbol x}$. Then $s_S\propto v_zv_x$, and the BGK operator and free-streaming denominator preserve parity under $v_x\mapsto-v_x$. Consequently
\begin{equation}
 \delta\rho_S=\int\dd^3v\,\delta f_S=0
\label{eq:rhozero}
\end{equation}
\emph{to all orders in the relaxation parameter $\nu$ within this linear homogeneous model}. The response instead occupies a transverse momentum block.

\subsection{Normalization of the transverse perturbation}
The leading weak-field, low-velocity geodesic Hamiltonian in the rest frame of an isolated Kerr black hole is
\begin{equation}
 h_{S}=2G\frac{\Sb\cdot(\boldsymbol{x}\times\boldsymbol{p})}{r^{3}}
 =\boldsymbol{p}\cdot\Ab_S(\boldsymbol{x}),\qquad
 \Ab_S=2G\frac{\Sb\times\boldsymbol{x}}{r^3}.
\label{eq:kerrham}
\end{equation}
In the Fourier convention $\widetilde f(\kb)=\int\dd^3x\,e^{-\ii\kb\cdot\boldsymbol{x}}f(\boldsymbol{x})$, one has
\begin{equation}
 \Ab_S(\kb)=-8\pi\ii G\frac{\Sb\times\kb}{k^2}.
\label{eq:Akerrnorm}
\end{equation}
Thus $\lambda_S\mathfrak c_S=-8\pi$ in Eq.~\eqref{eq:spinham}, with all signs referring to this Hamiltonian and Fourier convention. This fixes the \emph{far-field} normalization, but not strong-deflection or absorption contributions from the Kerr region.

There is a further distinction between normalizing the stationary spin field and constructing the metric of a moving source. Translating $\Ab_S(\boldsymbol x-\boldsymbol X(t))$ defines the transverse vertex used here. In a weak-field Lorentz boost from the source frame to a medium frame in which the source moves with $\boldsymbol V$, the stationary perturbation $h_{0i}^{\rm metric}=-A_{S,i}$ also produces $h_{00}^{\rm metric}=2\boldsymbol V\cdot\Ab_S$ at first order in $V$ (signature $-+++$). See also the moving-multipole construction in Ref.~\cite{Zschocke2014}. For example, the associated scalar Hamiltonian term at low particle speed is $-\boldsymbol V\cdot\Ab_S$, so the leading boosted interaction contains a contribution of the form
\begin{equation}
 h_S^{\rm boost}=(\vb-\boldsymbol V)\cdot\Ab_S+\cdots .
 \label{eq:boostscope}
\end{equation}
When $V$ and $\sigma$ are comparable, the scalar term in Eq.~\eqref{eq:boostscope} can be as important as the transverse one. We first compute the response to $\vb\cdot\Ab_S$ alone and restore the scalar pair in Sec.~\ref{sec:combined}. This decomposition fixes the source coordinates and the weak-field convention. No individual contribution is assumed to be gauge invariant.

\subsection{Closed form of the transverse current}
Let $F_1(v_z)=\exp[-v_z^2/(2\sigma^2)]/(\sqrt{2\pi}\,\sigma)$ denote the one-dimensional marginal of $F_0$. Define
\begin{equation}
 \mathsf M_0(k,\omega,\nu)=
 \int\frac{\dd v_z}{\sqrt{2\pi}\sigma}
 \frac{e^{-v_z^2/(2\sigma^2)}}{\nu-\ii(\omega-kv_z)}.
\label{eq:mzero}
\end{equation}
Equation \eqref{eq:matrix} gives for the transverse mode
\begin{equation}
 a_x=\frac{b_x}{1-\nu\mathsf M_0},
\quad
 b_x=-\frac{\ii\lambda_SkA}{\sigma}
 \int\!\dd v_z\,\frac{F_1(v_z)v_z}{D(v_z)}.
\end{equation}
Using
\begin{equation}
 \ii kv_z=D(v_z)-(\nu-\ii\omega)
\end{equation}
and adding the canonical-to-physical transport-velocity contact term, we obtain
\begin{equation}
 \delta\boldsymbol u_\perp^{\rm phys}
 =-\lambda_S\Ab_S
 \frac{\ii\omega\mathsf M_0}{1-\nu\mathsf M_0}.
\label{eq:transverseM}
\end{equation}
The integral is explicit:
\begin{align}
 \mathsf M_0&=-\frac{\ii}{\sqrt2k\sigma}Z(\zeta_\nu),
 &\zeta_\nu&=\frac{\omega+\ii\nu}{\sqrt2k\sigma}.
\end{align}
Therefore the closed analytic spin-induced transverse response is
\begin{equation}
 \delta\boldsymbol u_\perp^{\rm phys}
 =-\lambda_S\Ab_S\,
 \frac{\omega Z(\zeta_\nu)}{\sqrt2k\sigma+\ii\nu Z(\zeta_\nu)}.
\label{eq:transverseZ}
\end{equation}
An additional analytic result follows in the weak-collision regime $|\nu|/(\sqrt2k\sigma)\ll1$ away from singular response points. Set $b_k=\sqrt2k\sigma$ and $\zeta=(\omega+\ii0^+)/b_k$. Expansion of Eq. \eqref{eq:transverseZ} gives
\begin{align}
 \delta\boldsymbol u_\perp^{\rm phys}
 ={}&-\lambda_S\Ab_S\,\zeta\Bigg[Z(\zeta)
 +\frac{\ii\nu}{b_k}\nonumber\\
 &\times\bigl(Z'(\zeta)-Z(\zeta)^2\bigr)
 +O\!\left(\frac{\nu^2}{b_k^2}\right)\Bigg].
\label{eq:weaknu}
\end{align}
Since $Z'(\zeta)=-2[1+\zeta Z(\zeta)]$, this is an explicit first-order collision correction, not an unspecified phenomenological coefficient. Its domain excludes hydrodynamic poles, for which the nonperturbative result \eqref{eq:transverseZ} must be used.

The pole structure has a direct interpretation: streaming transports the spin-induced current ballistically when $\nu/(k\sigma)\ll1$, whereas momentum-conserving collisions redistribute shear at $\nu/(k\sigma)\gg1$.  The numerator vanishes at zero driving frequency after the canonical-to-physical contact term is included.  This contact term is essential for describing a physical current instead of a gauge-dependent shift of canonical momentum.  Equation \eqref{eq:transverseZ} is one of the central calculable results of the model. It incorporates conserving elastic relaxation without a numerical orbit or wave simulation. In the hydrodynamic shear scaling $|\omega|\ll\nu$, $k\sigma\ll\nu$, expanding the denominator yields
\begin{equation}
 \delta\boldsymbol u_\perp^{\rm phys}
 \simeq-\lambda_S\Ab_S
 \frac{\ii\omega}{-\ii\omega+D_\eta k^2},
 \qquad D_\eta=\frac{\sigma^2}{\nu},
\label{eq:sheardiff}
\end{equation}
up to higher-order Knudsen corrections. The same Gaussian fourth-moment calculation gives a BGK shear viscosity $\eta_{\rm sh}=\rho_\chi\sigma^2/\nu$ (Appendix \ref{app:shear}). These relations characterize the stated model, not a generic SIDM differential scattering kernel.

\section{A restricted far-zone selection rule}
\label{sec:selection}
The force conjugate to source position $\boldsymbol X$ is $-\partial_{\boldsymbol X}h_{\rm int}$. At bilinear order in the scalar and transverse spin perturbations, its medium-mediated cross contribution is
\begin{align}
 F_{MS}^i={}&-\int\dd^3x\dd^3v\,
 \delta f_S\,\partial_{X_i}h_M\nonumber\\
 &-\int\dd^3x\dd^3v\,
 \delta f_M\,\partial_{X_i}h_S,
\label{eq:crossforce}
\end{align}
with the appropriate background and contact subtractions implicit in this canonical coupling. The first term vanishes because $\int\delta f_S\dd^3v=0$. In each Fourier mode, $\delta f_M$ is even under $v_x\mapsto-v_x$, whereas $\partial_{X_i}h_S\propto\vb\cdot\Ab_S$ is odd. The second term therefore also vanishes:
\begin{equation}
 \Fb_{MS}=0.
\label{eq:nogo}
\end{equation}
Equation \eqref{eq:nogo} applies only to the homogeneous, bilinear cross term of the prescribed scalar and transverse vertices. It does not include the scalar part of the boosted spin field in Eq.~\eqref{eq:boostscope}, nor the complete relativistic stress-energy reaction.
Strong deflection, absorption and stress flux can produce transverse forces beyond this calculation \cite{Dyson2024}.

\section{Density gradients and matching to Kerr scattering}
\label{sec:gradient}
\subsection{The explicit inhomogeneous source}
Let a slowly varying local equilibrium have $\gb=\nabla\ln\rho_\chi$. For a canonical Hamiltonian $h_S=\lambda_S\vb\cdot\Ab_S$, its Liouville source contains
\begin{equation}
 -\{f_0,h_S\}
 =-\lambda_S\Ab_S\cdot\nabla_{\boldsymbol x}f_0
 +\nabla_{\vb}f_0\cdot\nabla_{\boldsymbol x}h_S.
\label{eq:gradientpoisson}
\end{equation}
The first term explicitly includes
\begin{equation}
 Q_{S,\nabla}^{\rm explicit}
 =-\lambda_S f_0\Ab_S\cdot\gb,
\label{eq:gradsource}
\end{equation}
which is even under the transverse-velocity reflection and can produce a density moment. With Eq. \eqref{eq:spinham}, its Fourier structure is proportional to
\begin{equation}
 \Ab_S\cdot\gb
 \propto\frac{\ii G}{k^2}
 \Sb\cdot(\kb\times\gb).
\label{eq:pseudosource}
\end{equation}
It is therefore not excluded by the homogeneous selection rule. However, Eq. \eqref{eq:gradsource} is only \emph{one} gradient-order term: a consistent WKB expansion must also retain gradients of $\sigma$, of the background potential, and of the kinetic streaming operator. Calling the source in Eq. \eqref{eq:gradsource} the entire gradient-induced force would be unjustified.

Write the kinetic operator as $\mathscr L=\mathscr L_{\rm hom}+\mathscr L_\nabla+\cdots$ and the perturbing source as $Q=Q_0+Q_\nabla+\cdots$. Then
\begin{equation}
 \delta f_\nabla
 =\mathscr L_{\rm hom}^{-1}
 \left(Q_\nabla-\mathscr L_\nabla\delta f_0\right),
\label{eq:wkb}
\end{equation}
with retarded inverses and a specified equilibrium halo. It is Eq. \eqref{eq:wkb}, not Eq. \eqref{eq:gradsource} alone, that must enter any force coefficient.

\subsection{The need for near-zone matching}
Using the scales in Eq.~\eqref{eq:scalesphysics}, define a local Knudsen number

\begin{equation}
 \mathrm{Kn}_{\rm foc}=\lambda_{\rm mfp}/b_{\rm foc}.
\label{eq:kn}
\end{equation}
The full spin-dependent force involves the Kerr near-region and the SIDM far-region. In a matched description one may write schematically
\begin{equation}
 \Fb_{S}^{\rm full}
 =\Fb_{S}^{\rm Kerr,near}(\Lambda)
 +\Fb_{S}^{\rm SIDM,far}(\Lambda)
 -\Fb_{S}^{\rm overlap}(\Lambda),
\label{eq:match}
\end{equation}
with the arbitrary matching scale $\Lambda$ canceling from the physical answer. A cancellation of the matching-scale dependence would be a result of a completed matching calculation, not an assumption that fixes any unknown coefficient. The far-zone calculation above fixes response kernels and symmetry restrictions; it does \emph{not} fix the boundary data and spin-dependent scattering coefficients in the near region. Explicit microscopic differential cross sections and black-hole absorption data are required for a numerical coefficient, and remain independent inputs to the matching problem.

\section{Finite-collisionality gradient response in an isothermal patch}
\label{sec:finitegrad}
We specialize Eq.~\eqref{eq:wkb} to a supported isothermal medium. The expansion is first order in the density gradient but retains the full dependence on the relaxation rate.

\subsection{Consistent first-gradient kinetic expansion}
We take a static, isothermal, locally Maxwellian equilibrium in an external supporting potential $\Phi_0$,
\begin{equation}
 f_0(\boldsymbol x,\vb)=\rho_0(\boldsymbol x)F_0(\vb),\qquad
 \gb=\nabla\ln\rho_0=-\frac{\nabla\Phi_0}{\sigma^2},
 \label{eq:iso_equil}
\end{equation}
where $\sigma$ and the five-moment BGK rate $\nu$ are frozen constants across the response patch. Thus the equilibrium acceleration is $\boldsymbol a_0=-\nabla\Phi_0=\sigma^2\gb$. The local model treats $\gb$ as constant to first order and the supporting potential as locally affine, so that the relative perturbation $\delta f/f_0$ can be expanded in plane waves with constant coefficients except for the retained background acceleration. The gradient is small in the WKB sense $|\gb|/k\ll1$. This does not solve the global density-envelope or boundary problem. A microscopic SIDM rate generally depends on local density; gradients of $\nu$ have to be added before interpreting the kernel as a full halo result. In particular, this \emph{isothermal} local equilibrium and the \emph{isentropic} hydrodynamic cusp in Sec.~\ref{sec:acoustic} are distinct thermodynamic backgrounds.

Use the spin Hamiltonian $h_S=\vb\cdot\Ab_S$ and the canonical perturbation $\delta f_S=f_0(g_0+g_1+\cdots)$, where $g_j$ is order $|\gb|^j$. With $\kb=k\hat{\boldsymbol z}$ and $\Ab_S=A\hat{\boldsymbol x}$, the gradient-free equation is
\begin{equation}
 (D-\nu\Pb)g_0=-\frac{\ii kA}{\sigma^2}v_zv_x,
 \qquad D=\nu-\ii(\omega-kv_z).
 \label{eq:g0}
\end{equation}
As shown in Appendix~\ref{app:finitegrad}, its solution is $g_0=v_x H(v_z)$ with
\begin{equation}
 H(v_z)=\frac{-\ii kAv_z/\sigma^2+\nu a_x/\sigma}{D},
 \quad a_x=-\frac{\ii kA}{\sigma}\frac{\av{v_z/D}_0}{1-\nu\mathsf M_0}.
 \label{eq:H0}
\end{equation}
The first-gradient equation, including the supporting background acceleration, is
\begin{equation}
 (D-\nu\Pb)g_1
 =-\Ab_S\cdot\gb-\sigma^2\gb\cdot\partial_{\vb}g_0.
 \label{eq:g1}
\end{equation}
The component $g_zv_xH'(v_z)$ is odd under $v_x\mapsto-v_x$ and cannot contribute to density. The even source, including \emph{both} terms in Eq.~\eqref{eq:g1}, simplifies exactly to
\begin{equation}
 s_{1,\mathrm{even}}(v_z)
 =\frac{\ii\omega\,\gb\cdot\Ab_S}
 {(1-\nu\mathsf M_0)D(v_z)}.
 \label{eq:s1even}
\end{equation}
Dropping the acceleration term in Eq.~\eqref{eq:g1} would miss this cancellation and would give an inconsistent gradient susceptibility.

\subsection{Explicit three-moment retarded gradient kernel}
In the longitudinal moment sector $A,B\in\{0,z,4\}$, define
\begin{equation}
 (\mathsf M_L)_{AB}=\av{\psi_A\psi_B/D}_0,
 \qquad N_A=\av{\psi_A/D^2}_0.
 \label{eq:MLN}
\end{equation}
Taking moments of Eq.~\eqref{eq:g1} and using Eq.~\eqref{eq:s1even} gives the exact result, within the local frozen-$\nu$ conserving BGK model,
\begin{equation}
 \frac{\delta\rho_{S,\nabla}}{\rho_0}
 =\frac{\ii\omega(\gb\cdot\Ab_S)}{1-\nu\mathsf M_0}
 \left[(\mathsf I-\nu\mathsf M_L)^{-1}\boldsymbol N\right]_0.
 \label{eq:finitegradkernel}
\end{equation}
The expression is the \emph{bare} density response, before self-gravitational dressing. In a Jeans-stable patch, linear Poisson feedback gives $\delta\rho^{\rm dressed}=\delta\rho^{\rm bare}/[1+(4\pi G/k^2)\chi_\nu^R(k,\omega)]$, with the conserving scalar susceptibility $\chi_\nu^R$ computed from Eq.~\eqref{eq:finite}. The formulas for the leading-logarithmic force below assume $k\gg k_J$ so that this dressing is negligible. No velocity-space numerical solution is needed. The matrix entries are explicitly one-dimensional Gaussian integrals and hence expressible through $Z(\zeta_\nu)$ and its derivatives; a complete $3\times3$ representation is given in Appendix~\ref{app:finitegrad}. The retarded inverse is understood away from response poles. This kernel makes the collision rate dependence explicit without assigning a phenomenological spin-force coefficient.

For $\nu\ll k\sigma$ at fixed nonsingular $\omega/k\sigma$, Eq.~\eqref{eq:finitegradkernel} also gives an unambiguous first-collision correction. Denote by $\mathsf M_L^{(0)}$, $\mathsf M_0^{(0)}$ the $\nu=0$ moments, $N_A^{(0)}=\av{\psi_A/D_0^2}_0$, and $N_A^{(1)}=-2\av{\psi_A/D_0^3}_0$, where $D_0=-\ii(\omega-kv_z)$. Then
\begin{align}
 \frac{\delta\rho_{S,\nabla}}{\ii\omega\rho_0(\gb\cdot\Ab_S)}
 ={}&N_0^{(0)}+\nu\bigl[N_0^{(1)}+\mathsf M_0^{(0)}N_0^{(0)}\nonumber\\
 &+(\mathsf M_L^{(0)}\boldsymbol N^{(0)})_0\bigr]
 +O(\nu^2),
 \label{eq:weakgradnu}
\end{align}
where every coefficient reduces to analytically continued Gaussian moments of $Z$. Individual velocity integrals at $\nu=0$ are retarded distributions, not ordinary integrals across a pole. At fixed nonzero $k$ and bounded $\omega/(k\sigma)$, the integrated kernels are analytic near $\nu=0$; the expansion need not be uniform in the hydrodynamic or long-wavelength scaling.

\subsection{A closed collisionless spin--gradient wake}
At $\nu=0$, the matrix inverse in Eq.~\eqref{eq:finitegradkernel} becomes trivial. With $b_k=\sqrt2k\sigma$ and $\zeta=(\omega+\ii0^+)/b_k$,
\begin{equation}
 \av{D_0^{-2}}_0=-\frac{Z'(\zeta)}{b_k^2},\qquad
 Z'(\zeta)=-2[1+\zeta Z(\zeta)],
\end{equation}
and therefore
\begin{equation}
 \frac{\delta\rho_{S,\nabla}}{\rho_0}
 =\frac{\ii\omega(\gb\cdot\Ab_S)}{k^2\sigma^2}
 [1+\zeta Z(\zeta)].
 \label{eq:collgradient}
\end{equation}
Using the linearized Kerr far-field normalization of Eq.~\eqref{eq:Akerrnorm}, and writing $\boldsymbol P=\gb\times\Sb$, this is
\begin{equation}
 \delta\rho_{S,\nabla}=\frac{8\pi G\rho_0\omega}{k^4\sigma^2}
 (\kb\cdot\boldsymbol P)[1+\zeta Z(\zeta)].
 \label{eq:collgradientkerr}
\end{equation}
This density perturbation is odd under reversal of the secondary spin and proportional to the background stratification.  It captures a physical mechanism absent from a homogeneous calculation: differential transport of a transverse current across a density gradient.  It is a result for the \emph{gravitomagnetic scalar-wake channel} of an isothermal, weak-gradient, linear-response model, not the complete relativistic spin force.

For a source at constant velocity $\boldsymbol V$, set $\omega=\kb\cdot\boldsymbol V$, $s=V/(\sqrt2\sigma)$, and split $\boldsymbol P=\boldsymbol P_\perp+\boldsymbol P_\parallel$ relative to $\boldsymbol V$. Since
\begin{equation}
 \operatorname{Im}[1+\zeta Z(\zeta)]
 =\sqrt\pi\,\zeta e^{-\zeta^2},\quad\zeta=s\cos\vartheta,
\end{equation}
the Fourier angular integral of the \emph{scalar density-wake pull} can be done exactly:
\begin{align}
 \Fb_{S,\nabla}^{(\rho),\,\nu=0}
 ={}&-4\sqrt\pi\frac{G^2m_\star\rho_0V}{\sigma^2}
 \mathcal L_{\rm kin}\,s\nonumber\\
 &\times\bigl[\mathcal I_\perp(s)\boldsymbol P_\perp
 +2\mathcal I_\parallel(s)\boldsymbol P_\parallel\bigr].
 \label{eq:collforceclosed}
\end{align}
where the two functions are
\begin{align}
 \mathcal I_\parallel(s)={}&\frac{3\sqrt\pi}{4s^5}\operatorname{erf}(s)
 -e^{-s^2}\left(\frac1{s^2}+\frac{3}{2s^4}\right),
 \label{eq:ipar}\\
 \mathcal I_\perp(s)={}&\frac{\sqrt\pi(2s^2-3)}{4s^5}
 \operatorname{erf}(s)+\frac{3e^{-s^2}}{2s^4}.
 \label{eq:iperp}
\end{align}
These forms are understood by their regular $s\to0$ limits. The logarithm $\mathcal L_{\rm kin}=\int_{k_{\min}}^{k_{\max}}\dd k/k$ must be restricted to a Jeans-stable, locally homogeneous-in-scale, weak-deflection collisionless overlap interval, $kL_\rho\gg1$, $k\lambda_{\rm mfp}\gg1$, and $k\gg k_J$. We do not assign numerical endpoints from an arbitrary Coulomb logarithm. Appendix~\ref{app:collangular} provides the full angular reduction.

The limiting expansions are informative:
\begin{align}
 \mathcal I_\perp(s)&=\frac4{15}-\frac{4s^2}{35}+O(s^4),\nonumber\\
 \mathcal I_\parallel(s)&=\frac25-\frac{2s^2}{7}+O(s^4),
 \label{eq:smallvel}\\
 \Fb_{S,\nabla}^{(\rho),\,\nu=0}
 &=-\frac{4\pi G^2m_\star\rho_0}{V}\mathcal L_{\rm kin}\nonumber\\
 &\quad\times\left[\boldsymbol P_\perp+
 O\!\left(|\boldsymbol P|\frac{\sigma^2}{V^2}\right)\right],\quad V\gg\sigma.
 \label{eq:fastvel}
\end{align}
Thus the restricted collisionless scalar-wake force is analytic and smooth through $V/\sigma=O(1)$; its subsonic behavior is \emph{not} the sharp steady ideal-fluid threshold found in Sec.~\ref{sec:acoustic}. The latter uses an isentropic barotropic background, while the derivation of Eq.~\eqref{eq:finitegradkernel} assumes an isothermal supported Maxwellian. A genuine finite-Knudsen interpolation in an astrophysical cusp requires including spatial variations of $\nu$ and $\sigma$, entropy transport, the global equilibrium potential, and Kerr near-zone matching. Comparing Eqs.~\eqref{eq:collforceclosed} and \eqref{eq:gradforceclosed} therefore provides limiting \emph{model} diagnostics, not a universal spin-force interpolation law.

\section{Finite-collision-rate wake force}
\label{sec:finiteforce}
We now go beyond the density kernel in Eq.~\eqref{eq:finitegradkernel} and evaluate the source-position force \emph{at arbitrary positive relaxation rate} in the same well-defined local BGK model. We keep the wavenumber window explicit; the result is an exact analytic integral transform of the plasma dispersion function, not a universal elementary closed form or a computation of the full Kerr force.

\subsection{Dimensionless conserving response kernel}
With a real wavenumber $k>0$, define
\begin{equation}
 s=\frac{V}{\sqrt2\sigma},\qquad \xi=\widehat{\kb}\cdot\widehat{\boldsymbol V},\qquad
 a_\nu=\frac{\nu}{k\sigma},\qquad u=\sqrt2s\xi.
\end{equation}
Set $d(w)=a_\nu+\ii(w-u)$, $\dd\gamma(w)=e^{-w^2/2}\dd w/\sqrt{2\pi}$ and $h(w)=(w^2-1)/\sqrt6$, $j(w)=[(w^2-1)^2+4]/6$. The longitudinal moment block and vector are
\begin{align}
 \widehat{M}_0&=\int\frac{\dd\gamma(w)}{d(w)},\\
 \widehat{\mathsf M}_L&=\int\frac{\dd\gamma(w)}{d(w)}
 \begin{pmatrix}1&w&h\\ w&w^2&wh\\ h&wh&j\end{pmatrix},\\
 \widehat{\boldsymbol N}&=\int\frac{\dd\gamma(w)}{d(w)^2}
 \begin{pmatrix}1\\w\\h\end{pmatrix}.
\end{align}
These are not unspecified numerical response coefficients: the integrals are explicitly reducible to the plasma dispersion function. For example,
\begin{equation}
 \begin{aligned}
 \widehat{M}_0&=-\frac{\ii}{\sqrt2}Z\!\left(\frac{u+\ii a_\nu}{\sqrt2}\right),\\
 \widehat N_0&=-\frac12Z'\!\left(\frac{u+\ii a_\nu}{\sqrt2}\right),
 \end{aligned}
\end{equation}
and the remaining moments follow from the recursion for $Z$ given in Appendix~\ref{app:plasma}.

The finite-rate density response of Sec.~\ref{sec:finitegrad} reduces to the dimensionless scalar function
\begin{equation}
 \mathcal Q(s,\xi,a_\nu)=
 \frac{\left[(\mathsf I-a_\nu\widehat{\mathsf M}_L)^{-1}
 \widehat{\boldsymbol N}\right]_0}{1-a_\nu\widehat M_0}.
 \label{eq:Qfinite}
\end{equation}
For the stationary moving perturber, $\omega=kV\xi$. With $\boldsymbol P=\gb\times\Sb$, Eq.~\eqref{eq:finitegradkernel} and the matched weak-field Kerr Fourier potential of Eq.~\eqref{eq:Akerrnorm} give
\begin{equation}
 \delta\rho_{S,\nabla}(\kb,kV\xi)
 =\frac{8\pi G\rho_0V}{k^2\sigma^2}\,
 \xi(\widehat\kb\cdot\boldsymbol P)\mathcal Q(s,\xi,a_\nu).
 \label{eq:rhofinite}
\end{equation}
Equation~\eqref{eq:rhofinite} makes the angular and wavenumber dependence explicit.

\subsection{Angular reduction of the finite-rate force}
The density-wake gravitational pull is
\begin{equation}
 \Fb^{(\rho)}_{S,\nabla}=4\pi Gm_\star\mathrm{Re}
 \int\!\frac{\dd^3k}{(2\pi)^3}\frac{\ii\kb}{k^2}
 \delta\rho_{S,\nabla}(\kb,kV\xi).
\end{equation}
Project $\boldsymbol P$ onto the directions parallel and perpendicular to $\boldsymbol V$, $\boldsymbol P=\boldsymbol P_\parallel+\boldsymbol P_\perp$. The azimuthal integral is exact:
\begin{equation}
\int_0^{2\pi}\!\dd\varphi\,\widehat\kb
 (\widehat\kb\cdot\boldsymbol P)=
 \pi(1-\xi^2)\boldsymbol P_\perp+2\pi\xi^2\boldsymbol P_\parallel.
\end{equation}
Consequently the \emph{finite-collision-rate scalar-wake force} is
\begin{align}
\Fb^{(\rho)}_{S,\nabla}(\nu)
={}&-\frac{4G^2m_\star\rho_0V}{\sigma^2}
\int_{k_{\min}}^{k_{\max}}\frac{\dd k}{k}
\big[\mathcal K_\perp(s,a_\nu)\boldsymbol P_\perp\nonumber\\
&\quad+2\mathcal K_\parallel(s,a_\nu)
\boldsymbol P_\parallel\big],
\label{eq:forcefinite}
\end{align}
where the \emph{fully specified} dimensionless kernels are
\begin{align}
\mathcal K_\perp(s,a)&=\int_{-1}^{1}\!\dd\xi\,(1-\xi^2)\xi
\,\operatorname{Im}\mathcal Q(s,\xi,a),\label{eq:Kperp}\\
\mathcal K_\parallel(s,a)&=\int_{-1}^{1}\!\dd\xi\,\xi^3
\,\operatorname{Im}\mathcal Q(s,\xi,a).\label{eq:Kpar}
\end{align}
For steady motion, only the out-of-phase part of $\mathcal Q$ survives the real force projection. These kernels specify an integral representation at arbitrary finite rate. The sign of a mixed contribution is not constrained by positivity of the total dissipated power.

\subsection{Collisionless check and explicit first collision correction}
For $a=0$, Eq.~\eqref{eq:Qfinite} becomes
\begin{equation}
\mathcal Q(s,\xi,0)=1+\zeta Z(\zeta),\qquad\zeta=s\xi+\ii0^+.
\end{equation}
Therefore
\begin{equation}
\mathcal K_\perp(s,0)=\sqrt\pi s\mathcal I_\perp(s),\quad
\mathcal K_\parallel(s,0)=\sqrt\pi s\mathcal I_\parallel(s),
\end{equation}
in agreement with Eqs.~\eqref{eq:collforceclosed}--\eqref{eq:iperp}. Recovering these error-function expressions checks both the sign and the normalization of the force at finite collision rate.

For $\nu/(k_{\min}\sigma)\ll1$ and away from singular poles, let $d_0=\ii(w-u)$ and define $\widehat{M}_0^{(0)}=\av{d_0^{-1}}$, $\widehat{\mathsf M}^{(0)}_L=\av{\mathsf P_L/d_0}$, and the vectors
\begin{equation}
\widehat N_A^{(0)}=\av{\psi_A/d_0^2},\quad
\widehat N_A^{(1)}=-2\av{\psi_A/d_0^3},
\end{equation}
where $\mathsf P_L$ denotes the matrix of Gaussian polynomials in the preceding subsection. The first coefficient in the retarded expansion is then explicitly
\begin{align}
\mathcal Q(s,\xi,a)
&=\mathcal Q_0(s,\xi)+a\mathcal Q_1(s,\xi)+O(a^2),\\
\mathcal Q_1&=\widehat N_0^{(1)}
+\widehat M_0^{(0)}\widehat N_0^{(0)}
+(\widehat{\mathsf M}_L^{(0)}\widehat{\boldsymbol N}^{(0)})_0.
\label{eq:Q1}
\end{align}
Every term is an explicit derivative or polynomial moment of $Z(s\xi+\ii0^+)$; no unknown transport coefficient has been inserted. Write
\begin{align}
\mathcal J_\perp(s)&=\int_{-1}^{1}\!\dd\xi\,
(1-\xi^2)\xi\operatorname{Im}\mathcal Q_1(s,\xi),\\
\mathcal J_\parallel(s)&=\int_{-1}^{1}\!\dd\xi\,
\xi^3\operatorname{Im}\mathcal Q_1(s,\xi).
\end{align}
For finite $s$ and a fixed interval $0<k_{\min}<k_{\max}<\infty$, the retarded Gaussian moments are analytic functions of $a$ near zero, as follows from the analytic continuation of $Z$. At $a=0$ both moment denominators reduce to the identity. Compactness of $-1\leq\xi\leq1$ therefore yields a uniform sufficiently small neighborhood of $a=0$ in which the expansion can be integrated term by term. In this weak-collision regime the force is
\begin{align}
\Fb^{(\rho)}_{S,\nabla}(\nu)
={}&\Fb^{(\rho)}_{S,\nabla}(0)
-\frac{4G^2m_\star\rho_0V}{\sigma^2}
\frac{\nu}{\sigma}\left(\frac1{k_{\min}}-\frac1{k_{\max}}\right)\nonumber\\
&\times\big[\mathcal J_\perp(s)\boldsymbol P_\perp
+2\mathcal J_\parallel(s)\boldsymbol P_\parallel\big]
+O(\epsilon_\nu^2F_*).
\label{eq:forceweaknu}
\end{align}
Here $\epsilon_\nu=\nu/(k_{\min}\sigma)$, and the force scale is
\begin{equation*}
 F_*=\frac{4G^2m_\star\rho_0V}{\sigma^2}
 |\boldsymbol P|\ln\!\left(\frac{k_{\max}}{k_{\min}}\right).
\end{equation*} Equation~\eqref{eq:forceweaknu} reveals an important distinction: the leading collisionless result contains $\ln(k_{\max}/k_{\min})$, whereas the first collision coefficient carries the more infrared-sensitive $(k_{\min}^{-1}-k_{\max}^{-1})$. The signs of $\mathcal J_{\perp,\parallel}$ must be evaluated within a specified collision model; neither universal enhancement nor universal suppression follows from symmetry alone.

\subsection{An analytic low-speed sign of the collision correction}
A useful limit is $s\ll1$ with $a_{\max}=\nu/(k_{\min}\sigma)\ll1$. It allows a sign determination rather than merely an integral representation. Let $\zeta=s\xi$ and take the retarded boundary value of $Z$. Define $J_1=1+\zeta Z$, $J_2=\zeta+\zeta^2 Z$, and $W=2J_2-Z$, with primes denoting $\zeta$ derivatives. Evaluating the first row of the longitudinal moment block in Eq.~\eqref{eq:Q1} gives
\begin{align}
 \mathcal Q_1(\zeta)=\frac{\ii}{2\sqrt2}\biggl[
 -Z''+2ZZ'+2J_1J_1'
 +\frac16 WW'\biggr].
 \label{eq:Q1explicit}
\end{align}
The moments entering this expression are
\begin{align*}
 \widehat M_0^{(0)}&=-\ii Z/\sqrt2,&
 \widehat N_0^{(1)}&=-\ii Z''/(2\sqrt2),\\
 (\widehat{\mathsf M}_L^{(0)})_{0z}&=-\ii J_1,&
 (\widehat{\mathsf M}_L^{(0)})_{04}&=-\ii W/\sqrt{12},
\end{align*}
together with
\begin{equation*}
 \widehat{\boldsymbol N}^{(0)}=
 \left(-\frac{Z'}{2},-\frac{J_1'}{\sqrt2},-\frac{W'}{2\sqrt6}\right)^T.
\end{equation*} These expressions include the density, momentum, and energy moments rather than only a single density relaxation term.

The expansion $Z(\zeta)=\ii\sqrt\pi-2\zeta-\ii\sqrt\pi\zeta^2+4\zeta^3/3+O(\zeta^4)$ then gives
\begin{align}
 \mathcal Q_1(\zeta)
 &=\frac{\sqrt\pi}{3\sqrt2}
 +\ii\frac{9\pi-16}{6\sqrt2}\zeta+O(\zeta^2),\nonumber\\
 \operatorname{Im}\mathcal Q_1(\zeta)
 &=C_1\zeta+O(\zeta^3),\quad
 C_1=\frac{9\pi-16}{6\sqrt2}>0 .
 \label{eq:Q1lowspeed}
\end{align}
The oddness of the imaginary part follows from the reality relation in Appendix~\ref{app:checks}. Hence
\begin{align}
 \mathcal J_\perp(s)&=\frac{4}{15}C_1s+O(s^3),\nonumber\\
 \mathcal J_\parallel(s)&=\frac{2}{5}C_1s+O(s^3).
 \label{eq:Jlow}
\end{align}
Both coefficients are positive at sufficiently small nonzero $s$. With $\mathcal L=\ln(k_{\max}/k_{\min})$, define the dimensionless weighted collisionality
\begin{equation}
 \overline a=\frac{\nu}{\sigma\mathcal L}
 \left(k_{\min}^{-1}-k_{\max}^{-1}\right),\qquad
 C_{\rm col}=\frac{9\pi-16}{6\sqrt{2\pi}}.
 \label{eq:avcoll}
\end{equation}
Equations~\eqref{eq:forcefinite} and \eqref{eq:forceweaknu} become, in the joint low-speed and weak-collision limit,
\begin{align}
 \Fb_{S,\nabla}^{(\rho)}(\nu)
 ={}&-\frac{4\sqrt\pi G^2m_\star\rho_0 V}{\sigma^2}
 \mathcal L s\bigg[\frac4{15}\boldsymbol P_\perp
 +\frac45\boldsymbol P_\parallel\bigg]\nonumber\\
 &\times(1+C_{\rm col}\overline a)
 +O\!\left[sF_*\left(s^2+a_{\max}^2\right)\right].
 \label{eq:lowforce}
\end{align}
In particular, $C_{\rm col}\simeq0.816$; at fixed sufficiently small speed the derivative of both wake-response magnitudes with respect to $\nu$ at zero collision rate is positive. The correction is infrared sensitive because $\overline a$ weights the long-wavelength part of the response more strongly than the collisionless logarithm. This is a model-specific consequence of conserving relaxation, not a theorem that SIDM always enhances drag. The force still reverses under reversal of the spin, vanishes with the density gradient, and scales as $V^2$ at low speed. The result neither controls the full boosted Kerr force nor establishes the sign at $V/\sigma=O(1)$, as can occur in an EMRI cusp.

\section{Longitudinal reaction of a translating source}
\label{sec:combined}

\subsection{Specifying the force}

The pull in Eq.~\eqref{eq:forcefinite} is one entry of a mixed response.
To test cancellation we now fix the source trajectory, the interaction
and the definition of force. We take $\boldsymbol X=\boldsymbol Vt$,
$\boldsymbol V\cdot\gb=0$, constant spin and the isothermal equilibrium of
Sec.~\ref{sec:finitegrad}. We retain terms bilinear in the mass and spin
potentials and linear in $\gb$. Self-gravity of the response is neglected.
All sources and reaction vertices carry the same real, isotropic, smooth
window $W_k$. We take the sharp-band limit after combining the terms.
The window is fixed under translations of the source.

Write $\boldsymbol R=\boldsymbol x-\boldsymbol X$ and
$U=-Gm_\star/R$ before filtering. In the convention of
Eq.~\eqref{eq:boostscope}, the interaction per unit medium mass is
\begin{equation}
 h=U+h_A+B,\qquad h_A=\vb\cdot\Ab_S,\qquad B=-\boldsymbol V\cdot\Ab_S .
 \label{eq:hfullmodel}
\end{equation}
This keeps the lowest velocity order of the prescribed boosted spin
coupling. Terms proportional to $h_{ij}^{(S)}v_iv_j$ carry two more
powers of particle velocity than $B$. Throughout this section $\vb$
denotes the canonical velocity variable. For an interaction Lagrangian
$-\int f h\,\dd^3x\,\dd^3v$ the trajectory variation at fixed medium
variables gives
\begin{equation}
 F_i=-\int f\,\partial_{X_i}h\,\dd^3x\,\dd^3v
 +\frac{\dd}{\dd t}\int f\,\partial_{V_i}h\,\dd^3x\,\dd^3v .
 \label{eq:generalized}
\end{equation}
The last integral is time independent for steady translation along a
surface of constant density in our patch. We subtract the unperturbed
background and retain the mixed response. With
$\partial_i=\partial/\partial R_i$ it reads
\begin{equation}
 \begin{aligned}
 F_i^{\rm mix}=\int\dd^3x\,\bigl[&
 \delta\rho_A\,\partial_i U
 +\delta j_M^b\,\partial_i A_{S,b}\\
 &+\delta\rho_B\,\partial_i U+\delta\rho_M\,\partial_i B\bigr].
 \end{aligned}
 \label{eq:mixedforce}
\end{equation}
Here $\delta\boldsymbol j_M$ is the current induced by $U$ alone, for
which the canonical and transport velocities coincide. No contact
current from $h_A$ belongs in this term. We evaluate the component
parallel to $\boldsymbol V$, which fixes the power.

\subsection{A translation identity for the scalar pair}

Both before and after filtering, $\Ab_S=2\Sb\times\nabla U/m_\star$.
Thus for $\boldsymbol b=2\boldsymbol V\times\Sb/m_\star$,
\begin{equation}
 U+B=U(\boldsymbol R-\boldsymbol b)+O(S^2).
 \label{eq:translate}
\end{equation}
Translating the source and its force vertex together differentiates
the ordinary drag with respect to the common position. This accounts
for both scalar terms in Eq.~\eqref{eq:mixedforce} exactly once.
In the affine isothermal patch the relative kinetic operator is
translation invariant. Translating the local density multiplies it by
$1+\boldsymbol b\cdot\gb$ at the retained order, while the changes of
a first-gradient drag are of second gradient order. Writing
$\Fb_D=-D_{\rm drag}\widehat{\boldsymbol V}$, we obtain
\begin{equation}
 \delta\Fb_B=(\boldsymbol b\cdot\gb)\Fb_D
 =\frac{2V D_{\rm drag}}{m_\star}\boldsymbol P_\parallel .
 \label{eq:Bforce}
\end{equation}
This cancellation in a uniform background follows from translation
invariance. It would be missed by using the density sourced by $B$
only. The displacement in Eq.~\eqref{eq:translate} is an identity
between potentials in a fixed choice of source coordinates.

\subsection{Direct calculation of the current reaction}

Use $\boldsymbol w=\vb/\sigma$, $w=w_z$ and
$a=\nu/(k\sigma)$, with $d=a+\ii(w-u)$ as in Sec.~\ref{sec:finiteforce}.
Let $L=d-a\Pb$, $r_v=L^{-1}1$, $\beta_A=\av{\psi_A r_v}_0$ and
$\mathcal R=1+\ii u\beta_0$. At zero gradient the response to $U$ is
\begin{align}
 g_M^{(0)}&=-\frac{U}{\sigma^2}(1+\ii u r_v),&
 \delta\rho_M^{(0)}&=-\frac{\rho_0 U}{\sigma^2}\mathcal R,\\
 \delta\boldsymbol u_M^{(0)}
 &=-\frac{\omega\kb U}{k^2\sigma^2}\mathcal R,&
 \beta_z&=-\ii\mathcal R.
 \label{eq:massvel}
\end{align}
The last equality is the density moment of $Lr_v=1$.
For the first gradient the acceleration term gives
\begin{equation}
 g_M^{(1)}=\frac{\ii u U}{k\sigma^2}
 L^{-1}\big(\gb\cdot\nabla_{\boldsymbol w}r_v\big).
 \label{eq:massgrad}
\end{equation}
Two identities connect this expression to the density kernel.
With $N_d=\av{d^{-2}}_0$ they are
\begin{align}
 \mathcal Q&=\frac{\av{r_v/d}_0}{1-a\widehat M_0},\\
 \mathcal R-\mathcal Q
 &=\frac{2a\beta_4 N_d}{\sqrt6(1-a\widehat M_0)} .
 \label{eq:ward}
\end{align}
For the first identity use the symmetry of $L$ under the Gaussian
bilinear pairing (without complex conjugation) and take the number
moment of $L^{-1}d^{-1}$. For the second, differentiate
$r_v=(1+a\sum_A\beta_A\psi_A)/d$ with respect to $w$, holding the
moments fixed. Gaussian integration by parts yields
\begin{equation}
 \begin{aligned}
 \beta_z&=a\beta_z\widehat M_0+
 \frac{2a\beta_4}{\sqrt6}\av{w/d}_0-\ii\av{r_v/d}_0,\\
 \av{w/d}_0&=-\ii N_d .
 \end{aligned}
\end{equation}
Equation~\eqref{eq:ward} follows on using Eq.~\eqref{eq:massvel}.
The difference between the two kernels is carried by the energy
moment in this closure.

The transverse inverse satisfies
$L^{-1}w_x=w_x/[d(1-a\widehat M_0)]$, while
$\partial_{w_x}r_v=2a\beta_4w_x/(\sqrt6\,d)$.
The $w_x$ moment of Eq.~\eqref{eq:massgrad} therefore gives
\begin{equation}
 \Ab_S^*\cdot\delta\boldsymbol u_M^{(1)}
 =\frac{\ii\omega U}{k^2\sigma^2}(\gb\cdot\Ab_S^*)
 (\mathcal R-\mathcal Q).
\end{equation}
The force couples to a mass current. Expanding $\rho_0(\boldsymbol x)$
about the source adds the following term to the Fourier amplitude:
\begin{align}
 \frac{\delta\boldsymbol j_M^{(1)}}{\rho_0}
 &=\delta\boldsymbol u_M^{(1)}
 +\ii(\gb\cdot\nabla_{\kb})\delta\boldsymbol u_M^{(0)},\\
 \ii\Ab_S^*\cdot(\gb\cdot\nabla_{\kb})\delta\boldsymbol u_M^{(0)}
 &=-\frac{\ii\omega U}{k^2\sigma^2}
 (\gb\cdot\Ab_S^*)\mathcal R .
\end{align}
Only differentiation of the explicit vector $\kb$ survives the
contraction, since $\kb\cdot\Ab_S^*=0$. The Doppler frequency is
unchanged along the derivative because $\gb\cdot\boldsymbol V=0$.
With the common source phase removed, $U^*=U$ and $\Ab_S^*=-\Ab_S$.
Combining the last two contributions gives the mode identity
\begin{equation}
 \Ab_S^*\cdot\delta\boldsymbol j_M^{(1)}
 =-\frac{\ii\rho_0\omega U}{k^2\sigma^2}(\gb\cdot\Ab_S^*)\mathcal Q
 =U^*\delta\rho_A^{(1)} .
 \label{eq:currentidentity}
\end{equation}
The first two terms in Eq.~\eqref{eq:mixedforce} have the same
derivative factor $-\ii k_i$ multiplying these contractions. They
therefore add. In the collisionless limit $\mathcal R=\mathcal Q$,
and the entire current contribution comes from the density envelope.
Appendix~\ref{app:reciprocal} checks the sign of the longitudinal
reaction independently using velocity reversal and spatial reflection.

\subsection{Cancellation and its speed dependence}

Define the mass kernel and the longitudinal mixed coefficient by
\begin{align}
 \mathcal K_D(s,a)&=\int_{-1}^1\dd\xi\,\xi\,\operatorname{Im}\mathcal R,\nonumber\\
 D_{\rm drag}&=\frac{4G^2m_\star^2\rho_0}{\sigma^2}
 \int_{k_{\min}}^{k_{\max}}\frac{\dd k}{k}\mathcal K_D,\\
 H(s,a)&=2\mathcal K_\parallel(s,a)-\mathcal K_D(s,a).
\end{align}
The two equal current and density contributions and the scalar pair give
\begin{equation}
 \Fb^{\rm mix}_\parallel
 =-\frac{8G^2m_\star\rho_0V}{\sigma^2}\boldsymbol P_\parallel
 \int_{k_{\min}}^{k_{\max}}\frac{\dd k}{k}
 H\!\left(s,\frac{\nu}{k\sigma}\right).
 \label{eq:fullparallel}
\end{equation}
For a smooth filter, each integral carries $W_k^2$. A zero of this
coefficient cancels only the part of the longitudinal reaction odd
in spin. The ordinary drag remains.

For $a=0$ let $I_n=\int_{-1}^1\xi^n e^{-s^2\xi^2}\dd\xi$.
Equation~\eqref{eq:fullparallel} then involves
$H_0(s)=\sqrt\pi s(2I_4-I_2)$. Relative to the coefficient of
$\boldsymbol P_\parallel$ in Eq.~\eqref{eq:collforceclosed} the ratio is
\begin{equation}
 2-I_2/I_4\ \longrightarrow\ 1/3\qquad (s\to0^+).
 \label{eq:onethird}
\end{equation}
The absolute force vanishes at zero speed. For $s>0$ there is exactly
one zero $s_0$: the mean of $\xi^2$ in the probability measure
$\xi^2 e^{-s^2\xi^2}\dd\xi/I_2$ decreases from $3/5$ to zero, since
\begin{equation}
 \frac{\dd}{\dd(s^2)}\frac{I_4}{I_2}
 =-\frac{I_6 I_2-I_4^2}{I_2^2}<0.
\end{equation}
At the crossing this mean equals $1/2$. In particular $H_0'(s_0)<0$.
The sign change follows from the angular moments of the response.

For small $a$ write $\mathcal R=\mathcal R_0+a\mathcal R_1+O(a^2)$.
Expanding $\beta_0=[(I-a\widehat{\mathsf M}_L)^{-1}
\widehat{\mathsf M}_L]_{00}$ gives, in the notation of
Sec.~\ref{sec:finiteforce},
\begin{align}
 \mathcal R_1&=\ii\sqrt2\zeta\left[
 \frac{Z'}2-\frac{Z^2}2-J_1^2-\frac{W^2}{12}\right],\\
 \operatorname{Im}\mathcal R_1
 &=\frac{7\pi-24}{6\sqrt2}\zeta+O(\zeta^3).
\end{align}
Let $H_1=2\mathcal J_\parallel-
\int_{-1}^1 \xi\,\operatorname{Im}\mathcal R_1\,\dd\xi$.
With $\overline a$ and $a_{\max}$ defined above, the simple zero
continues locally to
\begin{equation}
 s_c=s_0-\overline a\,\frac{H_1(s_0)}{H_0'(s_0)}
 +O(a_{\max}^2).
 \label{eq:zeroshift}
\end{equation}
This local continuation makes no assumption about the number of
zeros at general collision rate. The displacement in
Eq.~\eqref{eq:zeroshift} assumes a spatially constant $\nu$.
If $|\nabla\ln\nu|\sim|\gb|$, gradients of the rate
enter both the wake and the translation of the ordinary drag at the
same order as the displayed shift. In the joint low-speed and
weak-collision expansion the band-averaged kernel is
\begin{align}
 \frac{1}{\mathcal L}\int_{k_{\min}}^{k_{\max}}\frac{\dd k}{k}H
 &=\frac{2\sqrt\pi}{15}s
 \left[1+C_{\rm mix}\overline a+O(s^2+a_{\max}^2)\right],\\
 C_{\rm mix}&=6C_{\rm col}-5\frac{7\pi-24}{6\sqrt{2\pi}}
 =\frac{19\pi+24}{6\sqrt{2\pi}}.
 \label{eq:cmix}
\end{align}
The large relative slope reflects partial cancellation of the
collisionless terms. Applying $C_{\rm col}$ of Eq.~\eqref{eq:lowforce}
to the sum would miss this effect.

\subsection{Dependence on the choice of source}

As a check on interpretation, replacing $B$ by $\lambda B$ with all
other ingredients fixed changes $H$ to
$2\mathcal K_\parallel-\lambda\mathcal K_D$. Its collisionless zero
then requires $I_4/I_2=\lambda/2$. This diagnostic varies the source
itself. A change of spin supplementary condition would also transform
the worldline and the other couplings. The zero for $\lambda=1$
belongs to Eq.~\eqref{eq:hfullmodel} in the stated convention.
Identifying an observable reversal would require a consistent worldline
prescription and a force matched to the inner scattering region.

\section{Acoustic response in a separate isentropic equilibrium}
\label{sec:acoustic}
We now change the equilibrium as well as the transport regime. The following sound-wave calculation assumes a constant background entropy and a nonempty fluid interval. Sending $\nu$ to infinity in the stratified isothermal model would retain its background entropy gradient.

\subsection{The conserving ideal-fluid limit}
Assume a nonrotating, hydrostatic, \emph{locally isentropic} SIDM background $p_0=K\rho_0^{5/3}$ with slowly varying $\rho_0(\boldsymbol{x})$, and let
\begin{equation}
 \gb=\nabla\ln\rho_0,\qquad
 L_\rho=|\gb|^{-1},\qquad kL_\rho\gg1.
\label{eq:gdef}
\end{equation}
In the five-moment, frequent-collision limit $k\lambda_{\rm mfp}\ll1$, number, momentum, and energy conservation lead to ideal-fluid equations. For an isentropic monatomic nonrelativistic gas the adiabatic sound speed is $c_s^2=(5/3)\sigma^2$ with local $\sigma^2=p_0/\rho_0$; it is generally position dependent. We leave $c_s$ explicit to keep the result applicable to other barotropic closures. The assumption of constant background entropy is essential: an isothermal but nonisentropic stratification carries an entropy-gradient source at the same order and cannot be described by Eq.~\eqref{eq:wavegrad} without additional terms. Let $\delta=\delta\rho/\rho_0$ and $\delta\boldsymbol{u}$ denote the \emph{physical} flow velocity perturbation. At first order in $\Sb$ and in the background gradient, the linearized continuity and Euler equations are
\begin{align}
 \partial_t\delta+\nabla\cdot\delta\boldsymbol{u}
 +\gb\cdot\delta\boldsymbol{u}&=0,\label{eq:contgrad}\\
 \partial_t\delta\boldsymbol{u}
 &=-c_s^2\nabla\delta+\partial_t\Ab_S
 +O(|\gb|\delta),\label{eq:eulergrad}
\end{align}
where the hydrostatic background force cancels the unperturbed pressure gradient. Terms $O(|\gb|\delta)=O(Sg^2)$ are beyond the calculation. The vector field $\Ab_S$ is transverse, $\nabla\cdot\Ab_S=0$ away from the source. Eliminating $\delta\boldsymbol{u}$ gives
\begin{equation}
 (\partial_t^2-c_s^2\nabla^2)\delta
 =-\gb\cdot\partial_t\Ab_S+O(Sg^2).
\label{eq:wavegrad}
\end{equation}
A moving source with $\boldsymbol X(t)=\boldsymbol Vt$ has frequency $\omega=\kb\cdot\boldsymbol V$. Retarded boundary conditions and Eq.~\eqref{eq:Akerrnorm} yield the \emph{explicit} density response
\begin{equation}
 \delta\rho_{S,\nabla}(\kb,\omega)=
 \frac{8\pi G\rho_0\,\omega\,
 \kb\cdot(\gb\times\Sb)}
 {k^2[c_s^2k^2-(\omega+\ii0^+)^2]}.
\label{eq:rhoacoustic}
\end{equation}
This result is accurate only to the displayed order in spin, density gradients, and the ideal-fluid expansion. A finite-Knudsen kinetic calculation requires the full conserving response of Sec.~\ref{sec:kinetics}, rather than inserting an arbitrary complex sound speed into Eq.~\eqref{eq:rhoacoustic}.

\subsection{Closed angular integration of the scalar-wake force}
We calculate specifically the Newtonian pull of the density wake in Eq.~\eqref{eq:rhoacoustic}, not the independent spin-force action on the mass-induced current,
\begin{equation}
 \begin{aligned}
 \Fb_{S,\nabla}^{(\rho)}
 ={}&4\pi Gm_\star\,\mathrm{Re}
 \int\frac{\dd^3k}{(2\pi)^3}\,\frac{\ii\kb}{k^2}\\
 &\times\delta\rho_{S,\nabla}(\kb,\omega=\kb\cdot\boldsymbol V).
 \end{aligned}
\label{eq:forceacousticstart}
\end{equation}
The source-position phase is understood to cancel at evaluation on the source trajectory. The imaginary part of the retarded sound propagator is
\begin{equation}
 \operatorname{Im}\frac1{c_s^2k^2-(\omega+\ii0^+)^2}
 =\pi\operatorname{sgn}(\omega)
 \delta(c_s^2k^2-\omega^2).
\label{eq:soundpole}
\end{equation}
For subsonic constant-speed motion, $V<c_s$, the delta function has no nontrivial angular support and this \emph{steady, infinite-duration, inviscid acoustic contribution} vanishes.  Physically, no propagating Mach cone is excited in this idealized limit.  A finite-duration source, an attenuating wave, an inhomogeneous global halo or a viscous near wake can have a nonzero subsonic response; our zero is not a general no-drag theorem. For $V>c_s$, use $\widehat{\boldsymbol V}=\boldsymbol V/V$, $\mathcal M=V/c_s$, and
\begin{equation}
 \boldsymbol P=\gb\times\Sb,\quad
 \boldsymbol P_{\parallel}=(\boldsymbol P\cdot\widehat{\boldsymbol V})\widehat{\boldsymbol V},\quad
 \boldsymbol P_{\perp}=\boldsymbol P-\boldsymbol P_{\parallel}.
\end{equation}
The angular integral is elementary and is evaluated in Appendix~\ref{app:acousticangular}. On a wavenumber interval in which local stratification, linearized Kerr, weak deflection, and hydrodynamics all overlap, the result is
\begin{align}
 \Fb_{S,\nabla}^{(\rho)}={}&
 -\frac{4\pi G^2m_\star\rho_0}{V}
 \mathcal L_{\rm hyd}\,\Theta(\mathcal M-1)
 \biggl[\left(1-\mathcal M^{-2}\right)\boldsymbol P_\perp\nonumber\\
 &\quad+2\mathcal M^{-2}\boldsymbol P_\parallel\biggr],
\label{eq:gradforceclosed}
\end{align}
with the \emph{matched-window} logarithm
\begin{equation}
 \mathcal L_{\rm hyd}=\int_{k_{\min}}^{k_{\max}}\frac{\dd k}{k}
 =\ln\frac{k_{\max}}{k_{\min}}.
\label{eq:hydlog}
\end{equation}
Here the scales must lie in an actual overlap domain
\begin{equation}
 L_\rho^{-1}\ll k_{\min}<k_{\max}\ll
 \min\{\lambda_{\rm mfp}^{-1},b_{\rm foc}^{-1}\},
\label{eq:overlapwindow}
\end{equation}
with a Jeans-stable infrared range. A sufficient local scale-separation condition for a nonempty acoustic interval is
\begin{equation}
 \max\{b_{\rm foc},\lambda_{\rm mfp}\}
 \ll \min\{L_\rho,k_J^{-1}\},
 \label{eq:windowcriterion}
\end{equation}
where $k_J$ denotes an appropriate local Jeans wavenumber. The frozen-frequency fluid approximation also requires $kV, kc_s\ll\nu$ in the BGK realization. Thus a sufficient transport condition is $\rho_\chi(\sigma_{\rm tr}/m_\chi)L_\rho\gg1$, along with weak deflection and the infrared condition. This is an analytic existence criterion for a scale window, not a demonstration that a particular astrophysical cusp satisfies it. The exact endpoints and contributions outside this interval must be supplied by the global halo and near-zone Kerr matching. In particular, Eq.~\eqref{eq:gradforceclosed} is \emph{not} a universal full Kerr--SIDM force law. The sharp sonic threshold is smoothed by sound attenuation, finite observation time, and nonlocal kinetic effects; none of those is retained here.

\subsection{A straight-line acoustic check}
For a barotropic flow driven by $U$, the retarded velocity field is
$\nabla\psi_M$ for zero initial vorticity. Put
$\Delta_s=c_s^2 k^2-(\omega+\ii0^+)^2$. Then
$\psi_M^{(0)}=\ii\omega U/\Delta_s$. Integrating by parts with
$\nabla\cdot\Ab_S=0$ gives
\begin{equation}
 \int \rho_0\Ab_S^*\cdot\nabla\psi_M\,\dd^3x
 =-\int\psi_M\Ab_S^*\cdot\nabla\rho_0\,\dd^3x .
\end{equation}
The right side already contains one gradient, so only the uniform
solution for $\psi_M$ is needed. For the longitudinal force one may
replace $\Ab_S$ by its derivative along $\boldsymbol V$, which remains
solenoidal. With the common window and the Fourier phases of
Eq.~\eqref{eq:currentidentity}, this yields the same longitudinal
contribution as the density pull. For steady supersonic translation
perpendicular to $\gb$, the mass drag in this band is
$4\pi G^2m_\star^2\rho_0\mathcal L_{\rm hyd}/V^2$ to leading logarithmic
order. Away from the sonic boundary it has no sound-speed dependence
at this order. Equations~\eqref{eq:Bforce} and \eqref{eq:gradforceclosed}
therefore give
\begin{equation}
 \Fb_\parallel^{\rm mix,ac}
 =-\frac{8\pi G^2m_\star\rho_0}{V}\mathcal L_{\rm hyd}
 (2\mathcal M^{-2}-1)\boldsymbol P_\parallel,\qquad \mathcal M>1 .
 \label{eq:acmix}
\end{equation}
Its zero at $\mathcal M=\sqrt2$ is conditional on rectilinear motion,
a fixed band and the interaction of Eq.~\eqref{eq:hfullmodel}.

\subsection{Density contribution in the local tangent approximation}
For the next application we isolate the density term in
Eq.~\eqref{eq:gradforceclosed}.
For a circular equatorial orbit in a power-law SIDM spike $\rho_0\propto r^{-\gamma}$, with $\boldsymbol V=V\hat{\boldsymbol\phi}$ and an aligned signed spin $\Sb=S_z\hat{\boldsymbol z}$, we have $\boldsymbol P=(\gamma S_z/r)\hat{\boldsymbol\phi}$. Consequently,
\begin{align}
 F_{S,\phi}^{(\rho)}
 &=-\frac{8\pi G^2m_\star\rho_0}{V^3}
 \frac{\gamma S_zc_s^2}{r}\mathcal L_{\rm hyd}\,
 \Theta(V-c_s),\label{eq:ftangclosed}\\
 P_{S}^{(\rho)}
 &=VF_{S,\phi}^{(\rho)}.
\label{eq:spinpowerclosed}
\end{align}
The sign reverses with the secondary spin orientation in our stated weak-field Hamiltonian convention. Compared with the leading-log supersonic nonspinning drag $F_D\simeq-4\pi G^2m_\star^2\rho_0\mathcal L_D/V^2$, the \emph{far-zone gradient-channel} ratio in geometrized units is
\begin{equation}
 \frac{|F_{S,\phi}^{(\rho)}|}{|F_D|}
 \simeq2\gamma|\chi_\star|\frac{m_\star}{r}
 \frac{c_s^2}{V}\frac{\mathcal L_{\rm hyd}}{\mathcal L_D},
 \quad S_z=\chi_\star m_\star^2.
\label{eq:force_ratio}
\end{equation}
The suppression by $m_\star/r$ is especially important in an EMRI. It limits the predictive importance of this \emph{particular} hydrodynamic gradient channel, without constraining the different, nonzero homogeneous relativistic Kerr-scattering force. For a collisionless Fourier window $k\lambda_{\rm mfp}\gg1$ the hydrodynamic calculation must not be extrapolated. Even $\mathrm{Kn}_{\rm foc}\gg1$ does not preclude a collisional far-zone interval when $\lambda_{\rm mfp}\ll L_\rho$; it describes only the focusing scale.

\section{An EMRI phase diagnostic for the density term}
\label{sec:phase}
The spinning secondary obeys a pole--dipole balance law of the form
\begin{equation}
 \frac{Dp^\mu}{\dd\tau}
 =-\frac12R^\mu{}_{\nu\alpha\beta}
 u^\nu S^{\alpha\beta}
 +F_{\rm env}^\mu+F_{\rm GSF}^\mu,
\label{eq:mpd}
\end{equation}
with a spin supplementary condition and, where applicable, an environmental torque equation. The vacuum spin--curvature term and the gravitational self-force $F_{\rm GSF}^{\mu}$ are distinct from the environmental reaction $F_{\rm env}^{\mu}$. The local density-wake force calculated in this paper supplies only one part of the latter. The relativistic orbital dynamics and GW fluxes of a spinning secondary discussed in Sec.~\ref{sec:intro} provide the baseline for a complete inspiral model; the following analytic application uses a more restrictive weak-field balance law.

For the following illustrative phase functional, restrict to a weak-field, quasi-circular, adiabatically evolving orbit in a static medium, with fixed secondary mass and spin. The relative velocity then equals the local orbital velocity to the retained order. For a moving medium, $\Fb_S\cdot\boldsymbol V$ describes relative-motion power, not in general the rate of change of orbital energy in the central-hole frame; accretion, spin torque and relativistic redshift factors would also require a separate balance calculation. Write the mechanical energy as $E(\Omega)=E_0(\Omega)+\delta E_S(\Omega)$ and the balance law as
\begin{equation}
 \dot E=-\mathcal F_0(\Omega)+P_S(\Omega),
 \qquad P_S=\Fb_S\cdot\boldsymbol V,
\label{eq:balance}
\end{equation}
where $\mathcal F_0>0$ may include vacuum gravitational radiation and already-established spin-independent environment losses. From $\dot\Phi_{\rm GW}=2\Omega$,
\begin{equation}
 \frac{\dd\Phi_{\rm GW}}{\dd\Omega}
 =\frac{2\Omega E'(\Omega)}{-\mathcal F_0+P_S}.
\label{eq:phibase}
\end{equation}
At first order in the additional spin/environment terms,
\begin{align}
 \delta\Phi_{\rm GW}
 ={}&-2\int_{\Omega_i}^{\Omega_f}\!\dd\Omega\,\Omega
 \biggl[\frac{\delta E_S'}{\mathcal F_0}\nonumber\\
 &\quad+\frac{E_0'P_S}{\mathcal F_0^2}\biggr]
 +O(\delta^2).
\label{eq:phasefunctional}
\end{align}
Thus, an aligned-spin transverse force in a locally homogeneous medium can shift the quasi-circular radial force balance even when its instantaneous power vanishes. Only if such a shift admits an effective circular energy relation can it be represented by the first term in Eq.~\eqref{eq:phasefunctional}; the existence of a transverse force does not establish a conservative Hamiltonian for general motion. A nonuniform halo can permit $P_S\neq0$ through Eqs. \eqref{eq:gradientbasis} and \eqref{eq:wkb}. Equation \eqref{eq:phasefunctional} is an \emph{analytic response functional}, not a quantitative phase prediction until $\delta E_S$ and $P_S$ have been calculated with the matched, physical force.

\subsection{Power of the density term}
In the circular adiabatic approximation, Eq.~\eqref{eq:spinpowerclosed} can be inserted into the phase functional \eqref{eq:phasefunctional}. For the dissipative part only, the result is the quadrature
\begin{equation}
 \delta\Phi_{S,\rm diss}^{(\rho)}
 =-2\int_{\Omega_i}^{\Omega_f}\dd\Omega\,
 \frac{\Omega E_0'(\Omega)}{\mathcal F_0(\Omega)^2}
 P_S^{(\rho)}[r(\Omega)],
\label{eq:phasespinanalytic}
\end{equation}
valid whenever the spin-dependent response is perturbative. Conservative corrections to $E(\Omega)$ and the Kerr near-zone contributions are separate terms; setting them to zero is not a statement that they vanish physically.

\subsection{An analytic EMRI phase in a hydrostatic SIDM cusp}
A self-consistent local example removes the need to prescribe the density and sound speed independently. Take a central-mass-dominated, isentropic ideal-gas cusp $p_0=K\rho_0^{5/3}$ in Newtonian hydrostatic equilibrium,
\begin{equation}
 \frac{\dd p_0}{\dd r}=-\rho_0\frac{M}{r^2}.
\end{equation}
Choosing the branch for which the integration constant in the hydrostatic enthalpy vanishes (not a generic boundary condition for a SIDM spike), the scale-free solution is
\begin{equation}
 \rho_0(r)=\rho_\ast\left(\frac{r_\ast}{r}\right)^{3/2},\qquad
 \sigma^2(r)=\frac{2M}{5r},\qquad
 c_s^2(r)=\frac{2M}{3r}.
\label{eq:isentropichalo}
\end{equation}
For a Newtonian circular orbit $V^2=M/r$, the Mach number is constant, $\mathcal M=\sqrt{3/2}>1$. Assuming an approximately constant overlap logarithm $\mathcal L_{\rm hyd}$ throughout a specified far-zone orbital interval, Eq.~\eqref{eq:ftangclosed} then simplifies to
\begin{align}
 F_{S,\phi}^{(\rho)}
 &=-\frac{8\pi m_\star\rho_0(r)S_z}{rV}\mathcal L_{\rm hyd},\nonumber\\
 P_{S}^{(\rho)}
 &=-\frac{8\pi m_\star\rho_0(r)S_z}{r}\mathcal L_{\rm hyd}.
\label{eq:cusppower}
\end{align}
Here $G=c=1$ and $S_z$ is signed. Here $L_\rho=2r/3$ and $b_{\rm foc}/L_\rho\sim15q/14$ with $q=m_\star/M$, while $\lambda_{\rm mfp}/L_\rho\sim3/[2r\rho_0(\sigma_{\rm tr}/m_\chi)]$. The latter must be small for the illustrative acoustic phase to be applicable. The central-mass-dominated equilibrium must also remain Jeans stable on the chosen wavelengths. For a pure leading-quadrupole vacuum reference, use
\begin{align}
 E_0(r)&=-\frac{m_\star M}{2r},
 &\Omega(r)&=\sqrt{\frac{M}{r^3}},\nonumber\\
 \mathcal F_0(r)&=\frac{32}{5}\frac{m_\star^2M^3}{r^5}.
\label{eq:newtonianbalance}
\end{align}
Inserting Eq.~\eqref{eq:cusppower} into Eq.~\eqref{eq:phasespinanalytic} and changing variables from $\Omega$ to $r$ gives
\begin{align}
 \delta\Phi_{S,\rm diss}^{(\rho)}
 &=-2\int_{r_i}^{r_f}\dd r\,
 \frac{\Omega(r) E_0'(r)P_{S}^{(\rho)}(r)}{\mathcal F_0(r)^2}\\
 &=\frac{5\pi}{128}\,\chi_\star
 \frac{\rho_\ast r_\ast^{3/2}}{M^{9/2}}
 \mathcal L_{\rm hyd}(r_f^5-r_i^5),
 \qquad S_z=\chi_\star m_\star^2.
\label{eq:closedphase}
\end{align}
This is a closed analytic expression for the dissipative contribution of the specified gradient-induced scalar-wake channel. The vacuum reference in Eq.~\eqref{eq:newtonianbalance} additionally requires ordinary environment losses to be perturbative relative to the vacuum GW flux; if they are not, the denominator in Eq.~\eqref{eq:phasespinanalytic} must include them. The secondary mass cancels at this order: the local spin force is relatively suppressed by $m_\star/r$, but the vacuum EMRI phase accumulation is inversely proportional to $m_\star$. Such cancellation does not imply a large observable effect; the result remains proportional to the small halo density and its restricted logarithmic matching window. For $S_z>0$ and $r_i>r_f$, the extra drag yields a negative dephasing in the displayed convention. Equation~\eqref{eq:closedphase} is valid only over a region satisfying the hydrodynamic overlap assumptions, $r\gg M$, perturbative backreaction and $\mathcal M>1$; it is \emph{not} the full GR/SIDM phase, which receives spin-curvature, relativistic scattering, conservative and waveform contributions.

\subsection{Why the straight-line zero does not determine a circular phase}
For aligned spin on a prescribed circular path,
$\boldsymbol b=b_r\widehat{\boldsymbol r}$ with $b_r=2VS_z/m_\star$.
At constant angular velocity, $\dot{\boldsymbol b}=\Omega b_r
\widehat{\boldsymbol\phi}$. The translated scalar source changes both its
radius and its speed. Their fractional changes are $b_r/r$ and
$\Omega b_r/V=b_r/r$, respectively. Both are of the same order as the
density change $-\gamma b_r/r$ for $\gamma=O(1)$. In addition, the
last term of Eq.~\eqref{eq:generalized} need no longer vanish.
Using the rectilinear ratio $2-\mathcal M^2$ to rescale
Eq.~\eqref{eq:closedphase} would thus be inconsistent. Even for
$\mathcal M^2=3/2$, the sign of the full circular phase cannot be
deduced from this argument. A calculation with a rotating source,
the global retarded Green function, and a common definition of the
representative worldline is required.

\section{Discussion and conclusions}
\label{sec:discussion}
A transverse velocity perturbation can move mass across a background
density gradient without compressing a uniform medium. The supporting
acceleration removes the static part of the resulting kinetic source.
The remaining response is proportional to
$\omega\,\kb\cdot(\gb\times\Sb)$ and depends on the conserved energy
moment. Its gravitational pull has a regular collisionless limit and
a first collision correction weighted towards long wavelengths.

A second result concerns the force assigned to the source. In steady
translation along a surface of constant density, the mass-induced current
contributes the same longitudinal reaction as the spin-induced density.
The two scalar terms amount to differentiating the mass drag with
respect to position. Their competition produces the angular combination
$2I_4-I_2$ in the collisionless limit. This combination has one
positive-speed zero. Its continuation at small relaxation rate is given
by Eq.~\eqref{eq:zeroshift}. The different slopes in
Eqs.~\eqref{eq:lowforce} and \eqref{eq:cmix} quantify the distinction
between a density measurement and the mixed reaction.

In geometrized units the gradient term carries a factor of order
$|\chi_\star|m_\star/L_\rho$ relative to ordinary drag, up to velocity
and response factors. The separate isentropic example illustrates how
one channel can enter a phase integral. A physical prediction for an
inspiral also requires the spatial variation of transport coefficients,
a microscopic collision law and matching to the inner Kerr region.
The straight-line zero is a check on such a calculation, not a
prediction that a black hole stops losing orbital energy.


\section*{Data availability}
This work is analytical. No observational or simulation data were
generated or analyzed. The equations and expansions used to obtain
the results are given in the text and appendices.

\appendix
\section{A reciprocity check on the longitudinal reaction}
\label{app:reciprocal}

There is an independent way to check the sign and factor of two in
Sec.~\ref{sec:combined}. It uses reflection along the trajectory and
velocity reversal. Take $y$ along $\boldsymbol V$ and consider one
longitudinal Fourier mode, $\omega=k_y V$. Keep the transverse spatial
coordinates in real space. Use equilibrium weight $f_0$ in the
bilinear pairing $(p,q)_0=\int f_0 p q\,\dd^3x\,\dd^3v$, per unit
longitudinal length. We assume a reflection-symmetric domain and
vanishing surface terms, with a positive retarded regulator.
For the unperturbed streaming operator
$D_0=\vb\cdot\nabla_{\boldsymbol x}-\nabla\Phi_0\cdot\nabla_{\vb}$
and collision operator $C=\nu(1-\Pb)$, let
\begin{equation}
 G_\omega=[-\ii(\omega+\ii0^+)+D_0+C]^{-1}.
\end{equation}
Since $D_0 f_0=0$, integration by parts gives $D_0^T=-D_0$.
The operator $C$ is symmetric in this pairing and commutes with
velocity reversal $T_v$. Hence $G_\omega^T=T_v G_\omega T_v$.
Transposition does not conjugate the retarded prescription.
Both vertices $h=U,h_A$ satisfy $Ch=0$. Their relative response is
\begin{equation}
 \begin{aligned}
 \frac{\delta f_h}{f_0}&=-\frac{1}{\sigma^2}G_\omega D_0 h
 =\mathsf R_\omega h,\\
 \mathsf R_\omega&=-\frac{1}{\sigma^2}
 [1+\ii(\omega+\ii0^+)G_\omega].
 \end{aligned}
\end{equation}
Now $U$ is even and $h_A$ is odd under $T_v$. Consequently,
$(h_A^*,\mathsf R_\omega U)_0=-(U,\mathsf R_\omega h_A^*)_0$.
Only spin perpendicular to the trajectory contributes to
$\boldsymbol V\cdot(\gb\times\Sb)$. For this spin orientation,
reflection of $y$ and $v_y$ maps $U$ to $U^*$ and $h_A^*$ to
$-h_A$. The latter minus sign follows because spin is axial.
The background and $\mathsf R_\omega$ are unchanged under this
reflection. Thus
\begin{equation}
 (h_A^*,\mathsf R_\omega U)_0=(U^*,\mathsf R_\omega h_A)_0 .
 \label{eq:reciprocal}
\end{equation}
The longitudinal force supplies the same $-\ii k_y$ on both sides.
This verifies the integrated current identity independently of the
moment inversion. The proof still works for a symmetric relaxation
rate varying across the trajectory, provided it is independent of $y$.
In that case the spatial response and the translation derivative of
the ordinary drag must be recomputed. Equation~\eqref{eq:fullparallel}
uses a spatially constant rate.

\section{Gaussian moment reduction and the plasma dispersion function}\label{app:plasma}
Choose $\kb=k\hat{\boldsymbol z}$ and $v_z=\sqrt2\sigma t$. Define
\begin{equation}
 Z(\zeta)=\frac1{\sqrt\pi}
 \int_{-\infty}^{\infty}\frac{e^{-t^2}}{t-\zeta}\,\dd t,
 \qquad \operatorname{Im}\zeta>0,
\end{equation}
with retarded analytic continuation. The moments
\begin{equation}
 J_n(\zeta)=\frac1{\sqrt\pi}
 \int_{-\infty}^{\infty}
 \frac{t^ne^{-t^2}}{t-\zeta}\,\dd t
\end{equation}
satisfy $J_0=Z$ and
\begin{equation}
 J_n=\zeta J_{n-1}+\frac1{\sqrt\pi}
 \int_{-\infty}^{\infty}t^{n-1}e^{-t^2}\dd t.
\end{equation}
In particular $J_1=1+\zeta Z$, $J_2=\zeta+\zeta^2Z$, and higher moments are equally explicit. Since $\psi_A\psi_B$ is polynomial in $\vb$, all entries of $\mathsf M$ and $\bm b$ are linear combinations of $J_n$ and Gaussian moments. To evaluate the transverse channel, note that
\begin{align}
 \mathsf M_0
 &=\frac1{\sqrt\pi}
 \int\frac{e^{-t^2}\dd t}{\nu-\ii\omega+\ii k\sqrt2\sigma t}\nonumber\\
 &=-\frac{\ii}{\sqrt2k\sigma}Z(\zeta_\nu),
 \quad \zeta_\nu=\frac{\omega+\ii\nu}{\sqrt2k\sigma}.
\end{align}
For $\nu\to0$, integration of $s_M/D$ yields Eq. \eqref{eq:chi0} and, in particular, the correct isothermal static response. The nonzero $\nu$ matrix remains five-moment conserving, unlike a naive replacement $\omega\mapsto\omega+\ii\nu$ in the collisionless density susceptibility.

\section{Derivation of the transverse kinetic current}\label{app:transverse}
For a transverse field $\Ab_S=A\hat{\boldsymbol x}$, we obtain the spin source $s_S=-\ii\lambda_SkA v_zv_x/\sigma^2$. Because transverse and longitudinal moment sectors decouple, the $x$ moment satisfies
\begin{equation}
 a_x=\frac{-\ii\lambda_SkA}{\sigma(1-\nu\mathsf M_0)}
 \int\dd v_z\,\frac{F_1(v_z)v_z}{D(v_z)}.
\end{equation}
Using $\ii kv_z=D-(\nu-\ii\omega)$, the canonical current is
\begin{equation}
 \delta u_x^{\rm can}=\sigma a_x
 =-\lambda_SA\left[1+
 \frac{\ii\omega\mathsf M_0}{1-\nu\mathsf M_0}\right].
\end{equation}
The Hamiltonian velocity is $\partial_{\vb}h=\vb+\lambda_S\Ab_S$; hence the physical first-order current differs by the contact term $+\lambda_SA$, giving Eq. \eqref{eq:transverseM}. This distinction avoids interpreting a purely canonical momentum shift as a physical current.

\section{Conserving BGK shear diffusivity}\label{app:shear}
The BGK Chapman--Enskog correction to a slowly varying local Maxwellian includes
\begin{align}
 \delta f_{\rm sh}
 ={}&-\frac{f_0}{2\nu\sigma^2}
 \left(v_iv_j-\frac{v^2}3\delta_{ij}\right)\nonumber\\
 &\times\left(\partial_i U_j+\partial_j U_i
 -\frac23\delta_{ij}\nabla\cdot\boldsymbol U\right).
\end{align}
Using the Gaussian fourth moment
\begin{equation}
 \av{v_iv_jv_kv_l}_0=\sigma^4
 (\delta_{ij}\delta_{kl}+\delta_{ik}\delta_{jl}+\delta_{il}\delta_{jk}),
\end{equation}
the shear stress becomes
\begin{equation}
 \delta\Pi_{ij}
 =-\frac{\rho_\chi\sigma^2}{\nu}
 \left(\partial_iU_j+\partial_jU_i
 -\frac23\delta_{ij}\nabla\cdot\boldsymbol U\right),
\end{equation}
which identifies $\eta_{\rm sh}=\rho_\chi\sigma^2/\nu$ and $D_\eta=\eta_{\rm sh}/\rho_\chi=\sigma^2/\nu$. These expressions are properties of the conserving BGK closure; a general SIDM differential cross section requires the corresponding linearized Boltzmann collision operator.

\section{Proof of the finite-collision-rate gradient kernel}
\label{app:finitegrad}
Let $w=v_z/\sigma$ with the one-dimensional Gaussian measure $\dd\gamma(w)=(2\pi)^{-1/2}e^{-w^2/2}\dd w$. The background equilibrium acceleration is $\boldsymbol a_0=\sigma^2\gb$. For a spin Fourier mode with $\kb=k\hat z$, $\Ab_S=A\hat x$, the homogeneous solution is $g_0=v_xH(v_z)$ with Eq.~\eqref{eq:H0}. The gradient source is $-Ag_x-\sigma^2g_xH(v_z)-\sigma^2g_zv_xH'(v_z)$, where $g_x=\gb\cdot\hat x$. The last term is odd in $v_x$ and does not enter the scalar density moment. Using the transverse current identity
\begin{equation}
 \sigma a_x+A=-A\frac{\ii\omega\mathsf M_0}{1-\nu\mathsf M_0}
\end{equation}
and the algebraic identity $\ii kv_z=D-\nu+\ii\omega$, one finds
\begin{align}
 -Ag_x-\sigma^2g_xH(v_z)
 &=g_x\frac{\ii\omega A-\nu(A+\sigma a_x)}{D}\nonumber\\
 &=\frac{\ii\omega Ag_x}{(1-\nu\mathsf M_0)D}.
\end{align}
This proves Eq.~\eqref{eq:s1even}. In the longitudinal BGK sector, define $h(w)=(w^2-1)/\sqrt6$ and $j(w)=[(w^2-1)^2+4]/6$. Gaussian transverse averaging gives
\begin{equation}
 \mathsf M_L=\int\!\frac{\dd\gamma(w)}{D(w)}
 \begin{pmatrix}
 1&w&h\\
 w&w^2&wh\\
 h&wh&j
 \end{pmatrix},
\end{equation}
where $h=h(w)$, $j=j(w)$, $D(w)=\nu-\ii\omega+\ii k\sigma w$, and
\begin{equation}
 \boldsymbol N=\int\!\frac{\dd\gamma(w)}{D(w)^2}
 \begin{pmatrix}1\\w\\(w^2-1)/\sqrt6\end{pmatrix}.
\end{equation}
Multiplying the gradient equation by $\psi_A$ and integrating gives $(\mathsf I-\nu\mathsf M_L)\boldsymbol a=\ii\omega(\gb\cdot\Ab_S)\boldsymbol N/(1-\nu\mathsf M_0)$, proving Eq.~\eqref{eq:finitegradkernel}. Each entry is a Gaussian moment of $1/D$ or $1/D^2$, and follows from $Z(\zeta_\nu)$ and its derivatives. This computation assumes a \emph{constant} model $\nu$ and $\sigma$; terms from their gradients are separate first-gradient sources in a general SIDM cusp.

\section{Angular reduction of the collisionless gradient force}
\label{app:collangular}
For real $\zeta=s\xi$ ($\xi=\widehat{\kb}\cdot\widehat{\boldsymbol V}$), retarded continuation gives $\operatorname{Im}Z(\zeta)=\sqrt\pi e^{-\zeta^2}$. Using Eq.~\eqref{eq:collgradientkerr} in the Newtonian scalar-wake force $4\pi Gm_\star\operatorname{Re}\int\dd^3k/(2\pi)^3\,(\ii\kb/k^2)\delta\rho$ yields
\begin{align}
 \Fb_{S,\nabla}^{(\rho),\nu=0}={}&
 -\frac{4G^2m_\star\rho_0V}{\pi\sigma^2}
 \mathcal L_{\rm kin}\sqrt\pi\,s\\
 &\times\int\!\dd\Omega_{\boldsymbol n}
 \boldsymbol n\,\xi^2(\boldsymbol n\cdot\boldsymbol P)e^{-s^2\xi^2}.
\end{align}
On a cone of fixed $\xi$, the azimuthal integral equals $\pi(1-\xi^2)\boldsymbol P_\perp+2\pi\xi^2\boldsymbol P_\parallel$. The remaining even integrals are
\begin{align}
 I_2(s)&=\int_{-1}^1\!\xi^2e^{-s^2\xi^2}\dd\xi
 =\frac{\sqrt\pi\,\operatorname{erf}s}{2s^3}-\frac{e^{-s^2}}{s^2},\\
 I_4(s)&=\int_{-1}^1\!\xi^4e^{-s^2\xi^2}\dd\xi\nonumber\\
 &=\frac{3\sqrt\pi\,\operatorname{erf}s}{4s^5}
 -e^{-s^2}\left(\frac1{s^2}+\frac3{2s^4}\right).
\end{align}
Therefore $\mathcal I_\perp=I_2-I_4$ and $\mathcal I_\parallel=I_4$, yielding Eqs.~\eqref{eq:collforceclosed}--\eqref{eq:iperp}. Their analytic low-$s$ limits follow by expanding the integrands before integration; the displayed error-function expressions contain cancellation of large terms for $s\ll1$ but are mathematically regular.

\section{Angular evaluation of the gradient-induced acoustic force}
\label{app:acousticangular}
We provide the finite angular integral underlying Eq.~\eqref{eq:gradforceclosed}. Write $\widehat{\kb}=\boldsymbol n$, $\omega=kV\xi$ and $\xi=\boldsymbol n\cdot\widehat{\boldsymbol V}$. From Eqs.~\eqref{eq:rhoacoustic} and \eqref{eq:soundpole},
\begin{align}
 \Fb_{S,\nabla}^{(\rho)}={}&
 -4G^2m_\star\rho_0 V
 \int\frac{\dd k}{k}\int\dd\Omega_{\boldsymbol n}\,
 \boldsymbol n\,|\xi|\nonumber\\
 &\times(\boldsymbol n\cdot\boldsymbol P)
 \delta(c_s^2-V^2\xi^2).
\label{eq:forceangstep}
\end{align}
For $V>c_s$, the two roots are $\xi_\pm=\pm c_s/V$, and
\begin{equation}
 \delta(c_s^2-V^2\xi^2)
 =\frac{\delta(\xi-c_s/V)+\delta(\xi+c_s/V)}{2Vc_s}.
\end{equation}
Azimuthal averaging on a cone of fixed $\xi$ gives
\begin{align}
 &\int_0^{2\pi}\dd\varphi\, n_i(\boldsymbol n\cdot\boldsymbol P)\nonumber\\
 &\quad=\pi(1-\xi^2)P_{\perp i}+2\pi\xi^2P_{\parallel i}.
\end{align}
Including the factor $|\xi|$ and adding both cones yields
\begin{align}
 &\int\dd\Omega_{\boldsymbol n}\,n_i|\xi|
 (\boldsymbol n\cdot\boldsymbol P)
 \delta(c_s^2-V^2\xi^2)\nonumber\\
 &\;=\frac{\pi\,\Theta(V-c_s)}{V^2}
 \biggl[\biggl(1-\frac{c_s^2}{V^2}\biggr)P_{\perp i}
 +2\frac{c_s^2}{V^2}P_{\parallel i}\biggr].
\end{align}
Substitution into Eq.~\eqref{eq:forceangstep} proves Eq.~\eqref{eq:gradforceclosed}. Its $\int\dd k/k$ dependence is the expected overlap-window logarithm, and it is not a prediction of the full infrared/ultraviolet finite parts. All formulas use the retarded prescription and the Fourier/Hamiltonian conventions explicitly stated in the main text.

\section{Retarded symmetry, dimensional checks, and regime separation}
\label{app:checks}
The real microscopic source is stationary in the comoving frame and the Maxwellian equilibrium is even under $\boldsymbol v\mapsto-\boldsymbol v$.  The retarded longitudinal density kernel obeys the reality relation
\begin{equation}
 \mathcal Q(-u,a)=\mathcal Q(u,a)^*,\qquad a\geq0,
\end{equation}
when the Fourier conventions and the analytic continuation are held fixed.  Consequently $\operatorname{Im}\mathcal Q$ is odd in $u$, and the products $\xi\operatorname{Im}\mathcal Q$ entering Eqs.~\eqref{eq:Kperp} and \eqref{eq:Kpar} are even.  This permits a stable representation as twice the integral over $0\leq\xi\leq1$.  It is also an immediate parity check on any proposed collisional correction.

The dimensions of Eq.~\eqref{eq:forcefinite} can be checked without assigning a value to the Coulomb logarithm: with $G=c=1$, the spin has dimensions of length squared and $\boldsymbol P=\boldsymbol g\times\boldsymbol S$ has dimensions of length.  With $G=c=1$, $m_\star\rho_0\boldsymbol P$ is dimensionless, as is force in geometrized units. Restoring $G$ in the weak-field coupling gives the prefactor displayed in the force law (with $c=1$).  For a meaningful finite-$k$ calculation one must separately enforce $kL_\rho\gg1$, $kb_{\rm foc}\ll1$, and a Jeans-stable infrared range.  The interpretation of $a_\nu=\nu/(k\sigma)$ changes between a collisionless window ($a_\nu\ll1$) and a fluid window ($a_\nu\gg1$); the two integrals cannot be joined without a consistent equilibrium and matching prescription.

For the collisionless angular integral the manifestly regular expressions
\begin{align}
 \mathcal I_\parallel(s)&=\int_{-1}^{1}\xi^4 e^{-s^2\xi^2}\,\dd\xi,\\
 \mathcal I_\perp(s)&=\int_{-1}^{1}(\xi^2-\xi^4)e^{-s^2\xi^2}\,\dd\xi
\end{align}
show that both functions are nonnegative and finite for all real $s$.  The error-function formulas in the main text are algebraically equivalent but have large cancellations at very small $s$.  These consistency checks do not establish the sign of the complete spin force, which contains additional Kerr near-zone processes.


\end{document}